\documentclass[superscriptaddress,pra,longbibliography, amsmath,amssymb,reprint,showkeys,showpacs]{revtex4-1}

\usepackage{graphicx}
\usepackage{amssymb}
\usepackage{amsmath,bm}
\usepackage{xcolor}
\usepackage{hyperref}

\hypersetup{
    colorlinks=true,
    linkcolor=blue,
    citecolor=blue,
    filecolor=cyan,
    urlcolor=cyan,
}
\newcommand{\bra}[1]{\left\langle {#1} \right|}
\newcommand{\ket}[1]{\left|  #1 \right\rangle}
\newcommand{\braket}[2]{\langle {#1} | {#2} \rangle}
\begin{document}

\title{Multiple-excitation bound states in the continuum in waveguide QED with delay}

\author{F. Giovine-López}
\thanks{These authors contributed equally to this work.}
\affiliation{Departamento de F\'isica, Facultad de Ciencias F\'isicas y Matem\'aticas, Universidad de Concepci\'on, Concepci\'on, Chile}

\author{F. M. Quinteros}
\thanks{These authors contributed equally to this work.}
\affiliation{Departamento de F\'isica, Facultad de Ciencias F\'isicas y Matem\'aticas, Universidad de Concepci\'on, Concepci\'on, Chile}

\author{P. Barberis-Blostein}
\affiliation{Instituto de Investigaciones en Matemáticas Aplicadas y en Sistemas, Universidad Nacional Autónoma de México, Ciudad Universitaria, 04510 DF, Mexico}

\author{P. Solano}
\email{psolano@udec.cl}
\affiliation{Departamento de F\'isica, Facultad de Ciencias F\'isicas y Matem\'aticas, Universidad de Concepci\'on, Concepci\'on, Chile}

\date{\today}

\begin{abstract}
In waveguide quantum electrodynamics, propagating photons mediate long-range interactions that allow for collective dark states. When the propagation delays between emitters cannot be neglected, the excitations are shared between the atoms and the guided field, turning dark states into bound states in the continuum (BICs). The many-excitation structure and population trapping probability of BICs remain open problems. Here, we establish an exact operator framework for the multi-excitation BIC subspace of an atomic chain coupled to a waveguide under the Bragg condition for an arbitrary delay. By promoting two-atom BICs to creation operators, we show that single-excitation BICs decompose into nearest-neighbor \textit{biclets}, and that the many-excitation dark subspace is spanned by the Rumer valence-bond basis. Because each BIC is uniquely fixed by its Markovian-dark atomic part and hard-core saturation forbids stationary BICs from sharing an atom, retardation preserves the Markovian dark-subspace dimension (trapping at most half as many excitations as atoms) while deforming its metric via photon dressing. Using the resulting dark-subspace projector to evaluate the trapping probabilities and state-preparation protocols, we find a half-filling crossover, where the dark-state storage probability decreases sharply with the mean pair delay. Above this threshold, full trapping from purely atomic states is exponentially suppressed, establishing practical limits on the preparation of stored excitations from atomic states in decoherence-free subspaces of extended emitter arrays.
\end{abstract}

\maketitle


\section{Introduction}

\label{sec:intro}


Waveguide quantum electrodynamics (wQED) investigates quantum emitters coupled to a one-dimensional continuum of propagating photonic modes~\cite{Roy2017,Gu2017,Chang2018,Sheremet2023}. Because transverse confinement prevents the guided field from diffracting, photon-mediated interactions between emitters do not decay with distance~\cite{Chang2012}, enabling collective radiative dynamics even across separations of several wavelengths~\cite{Solano2017}. Signatures of this long-range coupling, including collective radiance~\cite{vanLoo2013,Goban2015} and atom-like mirrors~\cite{Corzo2016,Mirhosseini2019}, have been demonstrated across diverse platforms, such as superconducting qubits coupled to transmission lines~\cite{vanLoo2013,Mirhosseini2019}, cold atoms near optical nanofibers~\cite{Vetsch2010,
SolanoAAMOP2017}, and quantum dots in nanophotonic waveguides~\cite{Lodahl2015}.


Most theoretical descriptions of the atomic state in wQED assume that
its density operator undergoes Markovian dynamics. Deriving this description from the full light-matter Hamiltonian requires assuming instantaneous photon propagation between emitters. However, this assumption breaks down once the inter-emitter travel time $\tau$ becomes comparable to the emitter lifetime $1/\gamma$—a regime naturally reached with macroscopically separated
emitters~\cite{Milonni1974,Sinha2020}, emitters in front of distant
mirrors~\cite{Dorner2002,Tufarelli2013}, superconducting slow-light
waveguides~\cite{Ferreira2021}, and giant artificial
atoms~\cite{Guo2017,Andersson2019}. In this regime, the field radiated by one emitter interferes with the ongoing decay of the others, generating atom--field entanglement; consequently, the Born approximation breaks down, and a Markovian description of the atomic dynamics is no longer valid.
Such retarded interactions give rise to phenomena that are absent in
Markovian systems, including enhanced superradiant bursts beyond the Dicke limit~\cite{DincBranczyk2019,Sinha2020,Capurso2026},
time-delayed feedback for photonic cluster-state
generation~\cite{Pichler2017,Ferreira2024}, and stationary
population trapping in bound states in the continuum
(BICs)~\cite{Tufarelli2013,Calajo2019,Carmele2020,AlvarezGiron2024}.


In the Markovian limit ($\gamma\tau \to 0$), the dissipative coupling of emitters arranged under the Bragg condition to the waveguide is governed by a single collective jump operator, yielding a Dicke-like collective decay~\cite{Dicke1954,Pichler2015,Paulisch2016,Albrecht2019}. The
kernel of this jump operator defines a decoherence-free subspace (DFS)
of purely atomic dark
states~\cite{Zanardi1997,Lidar1998,Paulisch2016}. For $N$ two-level
emitters and $M$ excitations, this subspace has a dimension
$\binom{N}{M}-\binom{N}{M-1}$, existing only up to half filling,
$M\le N/2$~\cite{Dicke1954,Holzinger2022}, and is spanned by products
of two-emitter singlets~\cite{Paulisch2016}, closely
related to dimerized and valence-bond subradiant states in emitter
arrays~\cite{Poshakinskiy2021,Shi2024,Calajo2025}. Because dark states
are immune to collective radiative decay, they provide a natural
architecture for waveguide quantum memories and protected
qubits~\cite{Paulisch2016,AsenjoGarcia2017}, motivating
both experimental demonstrations of multi-qubit dark-state
control~\cite{Zanner2022} and theoretical protocols for addressing
multi-excitation dark subspaces~\cite{Holzinger2022}.


However, finite emitter separation in any physical array entails a
nonzero propagation delay. Maintaining destructive interference
outside the array then requires a photonic component trapped between
the emitters, whose weight grows with $\gamma\tau$, converting purely
atomic dark states into atom--photon BICs embedded in the guided
continuum~\cite{vonNeumann1929,Hsu2016}. Such delayed BICs are well
understood for single emitters near
mirrors~\cite{Tufarelli2013,Calajo2019}, emitter
pairs~\cite{Facchi2016,AlvarezGiron2024,Magnifico2025}, and arbitrary
chains in the single-excitation sector~\cite{Facchi2019,Lonigro2021}.
For the linear dispersion of the guided mode, the atomic amplitudes 
still satisfy the Markovian dark condition,
preserving the subspace dimension $N-1$~\cite{Dinc2019} while
localizing inter-emitter correlations~\cite{Vera2026}. By contrast,
analytical understanding is lacking beyond a single excitation because
multiple excitations are dynamically emitted and reabsorbed by the
continuum, spanning a large Hilbert space where analytical
descriptions are cumbersome. Existing multi-excitation studies are consequently restricted to two or three emitters~\cite{Carmele2020,AlvarezGiron2024} and to numerical simulations of small ensembles,
including two-excitation trapping for $N=4$~\cite{ArranzRegidor2025}
and decay from the fully inverted state for $N\le8$, where population trapping was observed only in sectors with $M\le N/2$~\cite{Capurso2026}.


A general analytical characterization of the many-excitation dark subspace in the presence of delay is still lacking. Specifically, three questions remain open: whether retardation alters the dimension of the dark subspace (e.g., enabling BICs above half filling), what algebraic structure governs multi-excitation BICs, and how to project an arbitrary initial state onto them without solving the full non-Markovian dynamics. Answering these questions is essential to determine the maximum amount of excitation that an extended array can trap asymptotically and to establish the ensemble size up to which Markovian DFS protocols remain operationally viable, since for collective states the relevant memory time is the end-to-end delay of the array, measured against the collective lifetime~\cite{Mukhopadhyay2026}.


Here, we resolve these questions by establishing an exact operator
framework for the $M$-excitation dark subspace of $N$ two-level atoms
coupled to a bidirectional waveguide under the Bragg condition, valid
for arbitrary excitation number and arbitrary delay. Our central
finding is that retardation leaves the atomic structure and dimension
of the Markovian dark subspace completely intact, while deforming its
metric through photon dressing. By promoting two-atom BICs to composite BIC creation operators (BCOs), we show that any single-excitation BIC
of the chain decomposes into nearest-neighbor building
blocks---\emph{biclets}---whose commutation algebra contains
trapped-photon overlaps and an atomic hard-core term. In the many-excitation regime, BCOs acting on disjoint pairs of atoms create exact eigenstates with zero eigenvalue in the frame rotating at $\omega_0$, even when their trapped photons overlap. Since a two-level atom holds at most one excitation, two BCOs acting on the same atom break this stationarity, which is an exclusion rule forbidding two BICs from sharing an atom. All many-excitation dark states
are expanded in a linearly independent basis of noncrossing pairs
enclosing no unpaired atoms---the Rumer basis of valence-bond
theory~\cite{Rumer1932,Pauling1933,BeachSandvik2006}---whose
delay dependence enters solely through its Gram matrix, the matrix of overlaps between the basis states, obtained in
closed form as a permanent of single-excitation pair overlaps.


By inverting this delay-deformed metric, we obtain the orthogonal projector onto the $M$-excitation dark subspace, enabling us to evaluate the asymptotic probability of trapping all $M$ excitations and design optimal atomic state preparation protocols. For $M=1$, the inverse metric is the lattice Green's function of a screened Poisson equation with screening length $\simeq(\gamma\tau)^{-1/2}$ for $\gamma\tau\ll1$, which recovers the scaling of the correlation length found in Ref.~\cite{Vera2026}. For arbitrary $M$, we solve the inverse problem of preparing a target atom--photon BIC from a purely atomic state, showing that the preparation efficiency is upper bounded by the target atomic weight, and prove an exact identity that equates the mean trapped photon number to minus the logarithmic slope of the trapping probability with respect to the delay. At half filling, this trade-off between stored light and trapping probability is governed to leading order by $N\gamma\bar\tau$, where $\bar\tau$ is the mean pair delay. We uncover a crossover at a critical chain size $N_c\simeq4/\gamma\bar\tau$ where the dark state stores on average of the order of one waveguide photon, even though individual pairs hold a photon only with probability $\sim 1/N$, and trapping becomes maximally sensitive to retardation. Above $N_c$, trapping all excitations from atomic states becomes exponentially suppressed, establishing practical limits on the number of excitations that can be prepared from atomic states in decoherence-free subspaces of extended quantum systems and favoring modular quantum-memory architectures when $\gamma\tau$ is appreciable.


The remainder of this paper is organized as follows: Section~\ref{sec:model} introduces the wQED model under Bragg conditions. Section~\ref{sec:bco} constructs the two-atom BIC creation operator, derives the biclet decomposition and operator algebra, and establishes a hard-core exclusion rule. Section~\ref{sec:dark} proves the vectorial dark condition, bounds the dark subspace dimension, and introduces the Rumer basis. In Sec.~\ref{sec:projector}, we derive the multi-excitation Gram matrix and construct the orthogonal projector onto the dark subspace, which we apply in Sec.~\ref{sec:examples} to evaluate the trapped states that retain the initial $M$ excitations and the optimal atomic preparation protocols. Section~\ref{sec:sc-field} links the slope of the trapping probability to the stored photonic population. Section~\ref{sec:scaling} analyzes the scaling of population trapping with the delay and chain length across experimental platforms. Section~\ref{sec:discussion} summarizes the conclusions and future directions of this study.

\section{Model}
\label{sec:model}
\begin{figure}
    \centering
    \includegraphics[width=1\linewidth]{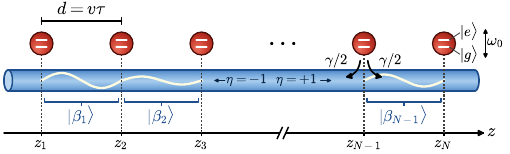}
    \caption{Schematic of the model: $N$ two-level atoms with transition frequency $\omega_0$ are placed at positions $z_1,\dots,z_N$ along an infinite waveguide, with equal spacing $d=v\tau$. Each atom decays at a rate $\gamma/2$ into each of the two propagation directions, $\eta=\pm1$. Under the Bragg condition, $\omega_0\tau=n\pi$, any dark state in the single-excitation sector can be expressed as a superposition of BICs, each formed by a pair of adjacent atoms. Here $|\beta_r\rangle$ denotes the BIC supported by atoms $r$ and $r+1$, in which the field amplitude (yellow curve) is confined to the segment between the two atoms.}
    \label{fig:Model}
\end{figure}

We consider $N$ identical two-level atoms, with ground and excited states, $|g\rangle$ and $|e\rangle$, respectively, and transition frequency $\omega_0$, coupled to the continuum of guided modes of a lossless one-dimensional waveguide. The emission into nonguided modes is neglected to focus on the nontrivial steady states of the system. The atoms are placed at positions $z_N>\dots>z_2>z_1$, with $z_1=0$ and uniform spacing $z_{r+1}-z_r=d$ (Fig.~\ref{fig:Model}), such that a photon exchanged between neighboring atoms accumulates the delay $\tau=d/v$ and the phase $\phi=\omega_0\tau$, with $v$ the group velocity. For an arbitrary pair of atoms we write $\tau_{ij} =\tau\bar z_{ij}$ and $\phi_{ij}=\phi\bar z_{ij}$, with $\bar z_{ij}=|z_i-z_j|/d$. Throughout this work, we assume the Bragg condition $\phi=n\pi$, with $n\in\mathbb N$.

The Hamiltonian of the system is $\hat H_0+\hat H_{\rm int}$, where
\begin{equation}
    \hat H_0=\hbar\omega_0\sum_{r=1}^{N}\hat\sigma^{(r)}_+\hat\sigma^{(r)}_- +\hbar\sum_{\eta=\pm1}\int_0^\infty d\omega_\alpha\,\omega_\alpha\, \hat{a}^\dagger_{\alpha,\eta}\hat a_{\alpha,\eta}
    \label{eq:H0}
\end{equation}
describes the free atoms and field. Here, $\hat{\sigma}^{(r)}_+=(\hat{\sigma}^{(r)}_-)^\dagger=|e_r\rangle\langle g_r|$ is the raising operator of atom $r$, and $\hat{a}^\dagger_{\alpha,\eta}$ creates a photon of frequency $\omega_\alpha$ propagating in direction $\eta=\pm1$, with $[\hat a_{\alpha,\eta},\hat a^\dagger_{\alpha',\eta'}]=\delta_{\eta\eta'}\delta(\omega_\alpha-\omega_{\alpha'})$. Within the dipole and rotating-wave approximations (RWA), the interaction Hamiltonian in the Schrödinger picture reads
\begin{equation}
    \hat H_{\rm int}=\hbar\sum_{r=1}^{N}\sum_{\eta=\pm1}\int_0^\infty
    d\omega_\alpha\,g_\alpha\,\hat\sigma^{(r)}_+\hat a_{\alpha,\eta}\,
    e^{ik_{\alpha\eta}z_r}+\mathrm{H.c.},
    \label{eq:Hint}
\end{equation}
where $g_\alpha$ is the coupling between the atom and the mode with frequency $\omega_\alpha$, and $k_{\alpha\eta}=\eta\omega_\alpha/v$ for a linear dispersion. In the RWA, the Hamiltonian conserves the total number of excitations, $\hat N=\sum_r\hat n_r+\sum_\eta\int_0^\infty d\omega_\alpha\, \hat a^\dagger_{\alpha,\eta}\hat a_{\alpha,\eta}$, with $\hat n_r=\hat\sigma^{(r)}_+\hat\sigma^{(r)}_-$.  

We move to the frame generated by $\hat U=e^{i\omega_0\hat Nt}$, in which the states are $|\tilde\psi(t)\rangle=\hat U|\psi(t)\rangle$ and the Hamiltonian is $\hat U(\hat H_0+\hat H_{\rm int})\hat U^\dagger-\hbar\omega_0\hat N$. Therefore, the free atomic part vanishes and the free field frequencies are shifted by the resonance frequency $\omega_0$. Since $\hat N$ commutes with $\hat H_{\rm int}$, $\hat H_{\rm int}$ keeps the time-independent form of Eq.~\eqref{eq:Hint}, unlike in the interaction picture generated by $\hat H_0$. In this frame the Hamiltonian becomes
\begin{align}
    \nonumber \hat H=&\hbar\sum_{\eta=\pm1}\int_{-\omega_0}^\infty d\Delta_\alpha\,\Delta_\alpha\,
    \hat a^\dagger_{\alpha,\eta}\hat a_{\alpha,\eta}\\
    &+\hbar\sum_{r=1}^{N}\sum_{\eta=\pm1}\int_{-\omega_0}^\infty
    d\Delta_\alpha\,g_\alpha\,\hat\sigma^{(r)}_+\hat a_{\alpha,\eta}\,
    e^{ik_{\alpha\eta}z_r}+\mathrm{H.c.},
    \label{eq:H}
\end{align}
with $\Delta_\alpha=\omega_\alpha-\omega_0$ and $k_{\alpha\eta}=\eta(\omega_0+\Delta_\alpha)/v$. Since the dynamics is dominated by modes near resonance, whose detunings are small compared to $\omega_0$, we extend the lower limit of the frequency integrals to $-\infty$. This restores the strictly causal character of the radiation exchange between atoms, which is lost when the RWA restricts the integrals to positive frequencies~\cite{Milonni1974,MilonniJamesFearn1995}. From here on, all states and the Hamiltonian $\hat H$ are those of this frame. Within a sector with $M$ excitations, this frame differs from the laboratory frame only by the global phase $e^{iM\omega_0t}$, so probabilities and expectation values of operators that conserve $\hat N$ are the same in both frames.

We work within the Wigner--Weisskopf approximation, $g_\alpha\approx g_0$, where the single-atom decay rate into the
waveguide is then $\gamma=4\pi|g_0|^2$, taking $g_0=\sqrt{\gamma/4\pi}$ real and positive without loss of generality. The non-Markovian behavior
originates from the propagation delay, with the Markovian limit
corresponding to $\gamma\tau\to0$. Within the same approximation, the annihilation component of the guided electric field at position $x$ reads
\begin{equation}
    \hat{\mathbf{E}}^{(+)}(x)=\mathcal{E}_0\hat{\mathbf e}_0\sum_{\eta=\pm1}\int_{-\infty}^\infty d\Delta_\alpha\,\hat a_{\alpha,\eta}\,e^{ik_{\alpha\eta}x},
    \label{eq:Efield}
\end{equation}
where $\mathcal E_0$ and $\hat{\mathbf e}_0$ are the field amplitude and polarization of the guided mode at $\omega_0$, and $\hat{\mathbf E}^{(-)}(x)=[\hat{\mathbf E}^{(+)}(x)]^\dagger$. Acting on a state of the rotating frame, Eq.~\eqref{eq:Efield} is the slowly varying envelope of the field. The field in the laboratory frame carries the additional factor $e^{-i\omega_0t}$, which cancels in the intensity.

As $\hat N$ is conserved, the Hilbert space decomposes into orthogonal sectors $\mathcal H_M$ with $M$ excitations, each spanned by states with $m$ excited atoms and $M-m$ photons. 
Within each sector, a generic state decays and its excitation is carried away by photons propagating to infinity. 
The states that do not decay and keep the $M$ excitations span the dark subspace $\mathcal D_M\subset\mathcal H_M$, which is invariant under $\hat H$. In the next section we define these nondecaying states.


\section{The BIC operator}
\label{sec:bco}

We define a BIC~\cite{vonNeumann1929,StillingerHerrick1975,Hsu2016} as any normalizable eigenstate of $\hat H$, $\hat H\ket\Psi=E\ket\Psi$ with $\langle\Psi|\Psi\rangle<\infty$. With delay, a BIC is an atom--photon superposition. Its photonic part is localized between the atoms, and the fields emitted by the atoms interfere destructively outside that region. Hence, a BIC does not radiate, even though its energy lies inside the continuum of guided photons.

The component of a state orthogonal to all BICs radiates, as shown explicitly in wQED for a single excitation and two emitters~\cite{Facchi2016}, so that the dark subspace $\mathcal D_M$ is spanned by the BICs.
In Sec.~\ref{sec:dark} we show that every BIC has a zero eigenvalue of $\hat H$, that is, an energy $M\hbar\omega_0$ in the laboratory frame. We also show that every BIC is fixed by its atomic part, which lies in the Markovian dark subspace, and we construct a basis of $\mathcal D_M$. In the Markovian limit the photonic components vanish, and $\mathcal D_M$ becomes the atomic dark subspace of the Markovian problem. In this section, we construct the BIC of two atoms from their dynamics and write it as a creation operator. We then derive the algebra and the exclusion rule of the products of these operators.

\subsection{Dynamical construction of the two-atom BIC}
\label{sec:construction}

We consider two atoms, $N=2$, at positions $z_i>z_j$ sharing a single excitation with the field, described by the ansatz 
\begin{align}
    \ket{\psi_B(t)} =& \sum_{r=i,j} a^{(r)}(t) \hat{\sigma}^{(r)}_+\ket{g_ig_j,\{0\}}
    \nonumber\\
    &+\sum_{\eta=\pm1}\int^\infty_{-\infty} d\Delta_\alpha\, b_{\alpha,\eta}(t) \hat{a}^\dagger_{\alpha,\eta}\ket{g_ig_j,\{0\}} ,
    \label{eq:ansatz}
\end{align}
where $|g_ig_j,\{0\}\rangle$ denotes both atoms in the ground state and the field in vacuum, and $a^{(r)}(t)$ and $b_{\alpha,\eta}(t)$ are the probability amplitudes of finding the $r$th atom excited, and a photon with frequency $\omega_\alpha$ and propagation direction $\eta$ at time $t$, respectively. The initial condition is $\ket{\psi_B(0)}=\tfrac{1}{\sqrt2}\big(\ket{e_ig_j}-e^{i\phi_{ij}}\ket{g_ie_j}\big)\ket{\{0\}}$, hence $a^{(i)}(0)=-e^{i\phi_{ij}}a^{(j)}(0)=1/\sqrt2$ and $b_{\alpha,\eta}(0)=0$. From the Schrödinger equation with the Hamiltonian~\eqref{eq:H},
\begin{align}
    \dot{a}^{(r)}(t) &= -i\sum_{\eta=\pm1}\int^\infty_{-\infty} d\Delta_\alpha\, g_{\alpha}e^{ik_{\alpha\eta}z_r} b_{\alpha,\eta}(t),
    \label{eq:eom-a}\\
    \dot{b}_{\alpha,\eta}(t) &= -i\Delta_\alpha b_{\alpha,\eta}(t)-i\sum_{r=i,j} g^*_\alpha e^{-ik_{\alpha\eta}z_r} a^{(r)}(t).
    \label{eq:eom-b}
\end{align}
Formally integrating Eq.~\eqref{eq:eom-b} and substituting into Eq.~\eqref{eq:eom-a}, the frequency integral is the resonant delta $2\pi\delta\big(t-T-\eta \tfrac{z_r-z_m}{v}\big)$, with $T$ the emission time and $m$ the emitting atom, counted with weight $1/2$ at the integration boundary, and one obtains the delay differential equation~\cite{Sinha2020} 
\begin{equation}
    \dot{a}^{(r)}(t) = -\frac{\gamma}{2} a^{(r)}(t)
    -\frac{\gamma}{2} e^{i\omega_0\tau_{ij}} a^{(r')}(t-\tau_{ij}) \Theta(t-\tau_{ij}),
    \label{eq:DDE}
\end{equation}
with $r'\neq r$. The first term is local dissipation and the second one is the retarded feedback mediated by the photon exchanged between both atoms. Using $\phi_{ij}=\omega_0\tau_{ij}=n\bar z_{ij}\pi$, from the Laplace transform of Eq.~\eqref{eq:DDE} we obtain
\begin{equation}
    \tilde{a}^{(i)}(s)=-e^{i\phi_{ij}}\,\tilde{a}^{(j)}(s)=\frac{1}{\sqrt2}\,
    \frac{1}{s+\frac{\gamma}{2}-\frac{\gamma}{2}e^{-\tau_{ij}s}}.
    \label{eq:laplace}
\end{equation}
The poles of Eq.~\eqref{eq:laplace} are given by the branches of the Lambert $W$ function. All poles except $s=0$ lie in $\mathrm{Re}\,s<0$ and correspond to decaying modes, while the pole $s=0$ neither decays nor grows in time; hence, it is the pole of the dark state. The full pole structure and the resulting outgoing radiation are derived in Appendix~\ref{app:poles}. Applying the final-value theorem to Eq.~\eqref{eq:laplace}, we obtain the stationary atomic amplitudes~\cite{Sinha2020},
\begin{equation}
    \lim_{t\to\infty}a^{(i)}(t)=-e^{i\phi_{ij}}\lim_{t\to\infty}a^{(j)}(t)=\frac{1}{\sqrt2}\frac{1}{1+\frac{\gamma\tau_{ij}}{2}}.
    \label{eq:fvt}
\end{equation}

Integrating Eq.~\eqref{eq:eom-b} on the stationary branch, the photonic amplitude splits into a bound part and a traveling part proportional to $e^{-i\Delta_\alpha t}$. The latter contains the pulse released during $0\le t\le\tau_{ij}$ and the radiation of the decaying poles, which leave the interatomic region and become orthogonal to the bound part for $t\to\infty$ (Appendix~\ref{app:poles}). The bound component reads 
\begin{align}
    b_{\alpha,\eta}= 
    i&\sqrt{\frac{\gamma}{2\pi}}  \frac{1}{1+\frac{\gamma\tau_{ij}}{2}}  \eta e^{-i\eta\frac{\phi_{ij}}{2}}  \notag
    \\
    &\times\frac{1}{\Delta_\alpha} e^{-ik_{\alpha\eta}(\frac{z_i + z_j}{2})}\sin\big(\Delta_\alpha \frac{\tau_{ij}}{2}\big)
    .
    \label{eq:b-unnorm}
\end{align}
Normalizing the full atom--photon state, the BIC reads
\begin{small}
\begin{align}
    |\psi_B\rangle= &\frac{1}{\sqrt{2 + \gamma\tau_{ij}}}
    \Big[ \hat{\sigma}^{(i)}_+-e^{i\phi_{ij}}\hat{\sigma}^{(j)}_+
    +i\sqrt{\frac{\gamma}{\pi}}\sum_{\eta=\pm1}\eta\,e^{-i\eta\phi_{ij}/2}
    \notag \\
     \times \int_{-\infty}^\infty & d\Delta_\alpha\,
    \frac{1}{\Delta_\alpha}\,
    e^{-ik_{\alpha\eta}\frac{z_i+z_j}{2}}
    \sin \Big(\Delta_\alpha\frac{\tau_{ij}}{2}\Big)\,
    \hat{a}^\dagger_{\alpha,\eta} \Big] |g_i g_j,\{0\}\rangle.
    \label{eq:BIC}
\end{align}
\end{small}
One can verify that Eq.~\eqref{eq:BIC} is an exact time-independent solution of Eqs.~\eqref{eq:eom-a}--\eqref{eq:eom-b}, an eigenstate of Eq.~\eqref{eq:H} with zero eigenvalue. In the laboratory frame, this state evolves as $e^{-i\omega_0t}\ket{\psi_B}$, with energy $\hbar\omega_0$.

In the BIC the two atomic terms of Eq.~\eqref{eq:BIC} contribute $2/(2+\gamma\tau_{ij})$ to the squared norm, so the probability of finding the photon between the atoms is
\begin{equation}
    P_{\rm ph}=\frac{\gamma\tau_{ij}/2}{1+\gamma\tau_{ij}/2}.
    \label{eq:Pph}
\end{equation}
It interpolates between a purely atomic subradiant state ($\gamma\tau_{ij}\to0$) and a photon-dominated bound state ($\gamma\tau_{ij}\gg1$).

Away from the Bragg condition, the fields emitted by the two atoms no longer cancel outside the pair. Hence, no stationary state exists, and the excitation trapped between the atoms is eventually released~\cite{Tufarelli2013,GonzalezBallestero2013}. Close to the Bragg condition, the BIC becomes a quasi-BIC, a long-lived resonance whose decay rate vanishes with the square of the deviation from that condition~\cite{Tufarelli2014,Facchi2016}. The same scaling holds for quasi-BICs in photonic structures~\cite{Koshelev2018}. Similar long-lived quasi-BICs appear for giant atoms~\cite{LuJia2025,Liu2026}, and between distant detuned emitters, they have been proposed as a resource for sensing~\cite{Dhara2026}. In the next subsection, we recast Eq.~\eqref{eq:BIC} as a creation operator.


\subsection{The BIC creation operator}
The term in brackets in Eq.~\eqref{eq:BIC} is the unnormalized BIC creation operator (BCO) $\hat B^\dagger_{ij}$, such that $|\psi_B\rangle=\hat B^\dagger_{ij}\ket{g_ig_j,\{0\}}/\sqrt{2+\gamma\tau_{ij}}$. Using $\hat a^\dagger_{\alpha,\eta}=\frac{1}{\sqrt{2\pi v}} \int_{-\infty}^{\infty}dx\,e^{ik_{\alpha\eta}x}\,\hat a^\dagger_\eta(x)$, where $\hat a^\dagger_\eta(x)$ creates a photon propagating in direction $\eta$ at position $x$, the BCO takes a real-space form, since the Fourier transform of $\sin(\Delta_\alpha\tau_{ij}/2)/\Delta_\alpha$ is supported on $[z_j,z_i]$. Then
\begin{small}
\begin{align}
    \hat{B}^\dagger_{ij}=&{} \hat\sigma^{(i)}_+-e^{i\phi_{ij}}\hat\sigma^{(j)}_+
    \notag\\
    &+i\sqrt{\frac{\gamma}{2v}}\sum_{\eta=\pm1}\eta
    \int_{z_j}^{z_i}dx\,e^{i\eta k_0(x-z_i)}\,\hat a^\dagger_\eta(x).
    \label{eq:BCO}
\end{align}
\end{small}

Finally, the field intensity of the BIC, $I(x)=\frac{\epsilon_0 c}{2}\langle\psi_B|\hat{\mathbf E}^{(-)}(x) \hat{\mathbf E}^{(+)}(x)|\psi_B\rangle$, follows from Eqs.~\eqref{eq:Efield} and \eqref{eq:BCO}, as
\begin{equation}
    I(x)=|\mathcal E_0|^2|\hat{\mathbf e}_0|^2
    \frac{\epsilon_0 c\pi\gamma}{1+\frac{\gamma\tau_{ij}}{2}} \mathbf{1}_{[z_j,z_i]}(x)
    \sin^2\big(k_0[x-z_i]\big),
    \label{eq:intensity}
\end{equation}
where $\mathbf{1}_{[z_j,z_i]}(x)$ is the indicator function of the interatomic segment. The trapped photon forms a standing wave with exactly $n\bar z_{ij}$ half-wavelengths between the atoms, which act as mirrors.


\subsection{Decomposition relation and biclets}
\label{sec:decomposition}
\label{sec:biclet-def}

Consider three atoms at positions $z_i>z_l>z_j$ with $\phi_{ij}$, $\phi_{il}$ and $\phi_{lj}=\phi_{ij}-\phi_{il}$ integer multiples of $\pi$, so that the intermediate atom sits at a node of the standing wave of $\hat B^\dagger_{ij}$. Then the BCO satisfies the \emph{decomposition relation}
\begin{equation}
    \hat B^\dagger_{ij}=\hat B^\dagger_{il}+e^{i\phi_{il}}\hat B^\dagger_{lj}.
    \label{eq:decomposition}
\end{equation}
Hence any BIC can be split at any intermediate node into two BICs that share the atom at that node. It follows from Eq.~\eqref{eq:BCO}, since the terms in $\hat\sigma^{(l)}_+$ cancel and the photonic integrals over $[z_j,z_l]$ and $[z_l,z_i]$ join into the one over $[z_j,z_i]$. Since Eq.~\eqref{eq:decomposition} is a superposition and not a product, it is not forbidden by the exclusion rule of Sec.~\ref{sec:exclusion}.

For the uniform chain of Sec.~\ref{sec:model}, every atom between $i$ and $j$ sits at a node of the field. By iterating Eq.~\eqref{eq:decomposition},
\begin{equation}
    \hat B^\dagger_{ij}=\sum_{r=j}^{i-1}e^{i\phi(i-r-1)}\,\hat B^\dagger_{r+1,r}.
    \label{eq:biclet-decomposition}
\end{equation}
Hence any BIC of the chain is a superposition of BICs formed by adjacent atoms, which we call \emph{biclets} (Fig.~\ref{fig:Model}),
\begin{equation}
    \ket{\beta_r}\equiv\hat B^\dagger_{r+1,r}| G^{(N)},\{0\}\rangle ,
    \qquad r=1,\dots,N-1,
    \label{eq:biclet}
\end{equation}
where $| G^{(N)},\{0\}\rangle $ denotes $N$ atoms in the ground state and the field in vacuum. In Sec.~\ref{sec:darkspace} we show that the $N-1$ biclets span the entire single-excitation dark subspace.

\subsection{Algebra of the BIC operators}
\label{sec:algebra}

To characterize products of BCOs, we write Eq.~\eqref{eq:BCO} as $\hat B^\dagger_{ij}=\sum_{r=1}^{N}u^{(ij)}_r\hat\sigma^{(r)}_+ +\hat F^\dagger_{ij}$, where $u^{(ij)}_r=\delta_{ri}-e^{i\phi_{ij}}\delta_{rj}$ are the atomic coefficients and $\hat F^\dagger_{ij}$ is the photonic part. For two BICs formed by the pairs $(i,j)$ and $(k,l)$, with $z_i>z_j$ and $z_k>z_l$, the commutator reads (Appendix~\ref{app:algebra})
\begin{equation}
    [\hat B_{ij},\hat B^\dagger_{kl}]=G_{ij,kl} \hat{1}+\hat\Lambda_{ij,kl},
    \label{eq:commutator}
\end{equation}
with
\begin{align}
    G_{ij,kl}&=\sum_{r=1}^{N}\big(u^{(ij)}_r\big)^*u^{(kl)}_r +\gamma\,\tau_{ij\cap kl}\cos\phi_{ik},
    \label{eq:G}\\
    \hat\Lambda_{ij,kl}&=-2\sum_{r=1}^{N}\big(u^{(ij)}_r\big)^*u^{(kl)}_r\, \hat n_r,
    \label{eq:Lambda}
\end{align}
where $\tau_{ij\cap kl}$ is the time of flight across the overlap of the segments $[z_j,z_i]$ and $[z_l,z_k]$. In addition, $[\hat B^\dagger_{ij},\hat B^\dagger_{kl}]=0$ for any two BICs.

The scalar $G_{ij,kl}$ has an atomic contribution that is nonzero only when the two BICs share an atom, and a photonic contribution given by the overlap of the two trapped photons. These overlaps are the elements of the Gram matrix of Sec.~\ref{sec:gram}.

The operator $\hat\Lambda_{ij,kl}$, also nonzero only when the BICs share an atom, stems from the hard-core nature of the atoms, $(\hat\sigma^{(r)}_+)^2=0$. Hence, BICs that share no atom have a commutator proportional to the identity and this commutator vanishes when their segments do not overlap. As shown in Sec.~\ref{sec:exclusion}, this hard-core term is at the origin of the exclusion rule.


\subsection{Exclusion rule}
\label{sec:exclusion}

We now consider two excitations and ask whether a product of two BCOs,
\begin{equation}
    \ket{\psi_{ij,kl}}=\hat B^\dagger_{kl}\hat B^\dagger_{ij}| G^{(N)},\{0\}\rangle ,
    \label{eq:two-BIC}
\end{equation}
is again a stationary state, assuming the uniform chain of Sec.~\ref{sec:model}. This is stated in the following theorem.

\medskip
\noindent\textbf{Theorem 1 (Exclusion rule).}
For the uniform chain at the Bragg condition, (i) the product $\ket{\psi_{ij,kl}}$ of two BCOs is stationary if and only if the pairs $(i,j)$ and $(k,l)$ share no atom, and (ii) every product of $M$ BCOs on pairwise disjoint pairs is an exact BIC with $M$ excitations and zero eigenvalue.
\medskip

\noindent\textbf{Proof.}
The action of $\hat H$ on a single BCO follows from the stationarity of $\hat B^\dagger_{ij}| G^{(N)},\{0\}\rangle $ and from the fact that every atom lies at a node of its field (Appendix~\ref{app:exclusion}),
\begin{equation}
    [\hat H,\hat B^\dagger_{ij}]=-2\hbar\sqrt{\frac{\gamma}{4\pi}}\sum_{r=1}^{N}u^{(ij)}_r\,\hat n_r\,\hat c^\dagger_r ,
    \label{eq:H-B}
\end{equation}
with $\hat c^\dagger_r\equiv\sum_{\eta}\int d\Delta_\alpha\,e^{-ik_{\alpha\eta}z_r}\,\hat a^\dagger_{\alpha,\eta}$. Only the hard-core term $\hat n_r$ remains and the other terms cancel by the stationarity of the BIC. Since $\hat H| G^{(N)},\{0\}\rangle =0$ and $\hat n_r| G^{(N)},\{0\}\rangle =0$, from Eq.~\eqref{eq:H-B},
\begin{equation}
    \hat H\ket{\psi_{ij,kl}}=[\hat H,\hat B^\dagger_{kl}]\hat B^\dagger_{ij}| G^{(N)},\{0\}\rangle .
\end{equation}
With $\hat n_r\hat B^\dagger_{ij}| G^{(N)},\{0\}\rangle =u^{(ij)}_r\hat\sigma^{(r)}_+| G^{(N)},\{0\}\rangle $, the only nonzero component of $\hat H\ket{\psi_{ij,kl}}$ is the atom--photon residual
\begin{align}
    \langle G^{(N)},\{0\}|\hat a_{\alpha,\eta}&\hat\sigma^{(r)}_-\,
    \hat H\ket{\psi_{ij,kl}}
    \notag\\
    &=-2\hbar\sqrt{\frac{\gamma}{4\pi}}\,
    e^{-ik_{\alpha\eta}z_r}\,u^{(ij)}_r u^{(kl)}_r .
    \label{eq:residual}
\end{align}

Since every BIC has zero eigenvalue (proved independently in Theorem~3, Sec.~\ref{sec:dimension}), $\ket{\psi_{ij,kl}}$ is stationary if and only if $\hat H\ket{\psi_{ij,kl}}=0$, and by Eq.~\eqref{eq:residual}, this holds if and only if the two pairs share no atom, which proves (i). For $M$ BCOs, by Leibniz's rule and Eq.~\eqref{eq:H-B}, every term of $\hat H\prod_s\hat B^\dagger_{\kappa_s}| G^{(N)},\{0\}\rangle$ is proportional to $u^{(\kappa_s)}_r u^{(\kappa_{s'})}_r$ with $s\neq s'$ (Appendix~\ref{app:exclusion}) and vanishes for pairwise disjoint pairs, which proves (ii).\hfill$\square$

\medskip
The origin of the exclusion rule is the hard-core constraint
$(\hat\sigma^{(r)}_+)^2=0$. In a single BIC, the emission of each atom is balanced by the photonic part of the BCO. Since $[\hat\sigma^{(r)}_-,\hat\sigma^{(r)}_+]=1-2\hat n_r$, when two BCOs act on the same atom, the coupling of that atom to the field changes sign and this balance is broken. This sign change corresponds to the term $\hat\Lambda_{ij,kl}$ of Eq.~\eqref{eq:commutator}.


\section{Dark subspace}
\label{sec:dark}

From the exclusion rule, it follows that any product of BICs that do not share an atom is stationary. Such products contain at most $N/2$ BICs, but with the exclusion rule alone, there could still be dark states that cannot be written as linear combinations of the products of BICs. In this section, we show that all dark states can be written as linear combinations of the products of BICs on disjoint pairs. In Sec.~\ref{sec:darkcondition} we derive the condition that the atomic part of any BIC must satisfy. In Sec.~\ref{sec:dimension} we show that every BIC is fixed by its atomic part, which bounds the dimension of $\mathcal D_M$. In Sec.~\ref{sec:rumer} we show that the products of BICs on disjoint pairs saturate this bound, and we select a linearly independent subset, the Rumer basis.

\subsection{Dark condition}
\label{sec:darkcondition}

We first consider a single excitation. A stationary state with zero eigenvalue of $\hat H$, the only eigenvalue allowed by Theorem~3  (Sec.~\ref{sec:dimension}), has constant probability amplitudes $\dot{a}^{(r)}(t)=0$ and $\dot b_{\alpha,\eta}=0$, by Eq.~\eqref{eq:eom-b} extended to $N$ atoms. Then the photonic amplitude is
\begin{align}
    b_{\alpha,\eta} &= -\sqrt{\frac{\gamma}{4\pi}} \frac{S_\eta(\Delta_\alpha)}{\Delta_\alpha},
    \label{eq:bB}\\
    S_\eta(\Delta_\alpha)&\equiv\sum_{r=1}^{N}e^{-ik_{\alpha\eta}z_r}\,a^{(r)},
    \label{eq:structure-factor}
\end{align}
where $S_\eta$ is the emission factor of the atomic chain. The photonic amplitude is normalizable---and therefore localized inside the chain---if and only if
$S_\eta(0)=0$ for both propagation directions. Otherwise $b_{\alpha,\eta}$ has a pole at $\Delta_\alpha=0$ with residue proportional to $S_\eta(0)$, and $\int d\Delta_\alpha|b_{\alpha,\eta}|^2$ diverges. Since the
factor $e^{-i\eta k_0z_r}=e^{i\phi_{r1}}$ does not depend on $\eta$
under the Bragg condition, both cases become the single \emph{dark condition}
\begin{equation}
\sum_{r=1}^{N}e^{i\phi_{r1}}\,a^{(r)}=0,
\label{eq:dark-condition}
\end{equation}
which does not depend on the delay. The atomic part of a single-excitation BIC must therefore be orthogonal
to the Markovian bright state
$\sum_r e^{i\phi_{r1}}\hat\sigma^{(r)}_+| G^{(N)},\{0\}\rangle $.

For $M>1$ excitations, photons can be emitted and reabsorbed while the
remaining excitations evolve, so the photonic amplitudes are no longer a function of the atomic amplitudes alone, as in Eq.~\eqref{eq:bB}. We therefore work directly with the definition of Sec.~\ref{sec:bco}, a normalizable eigenstate $\hat H\ket\Psi=E\ket\Psi$ with the eigenvalue $E$ not fixed a priori. The structure of these states is stated in the following theorem.

\medskip
\noindent\textbf{Theorem 2 (Structure of the BICs).}
Let $\ket\Psi$ be a BIC with $M$ excitations and eigenvalue $E$ of the uniform chain at the Bragg condition. Then $\ket\Psi$ contains no photon outside the chain, $\hat a_\eta(x)\ket\Psi=0$ for $x<z_1$ and $x>z_N$, and satisfies, for all $r$,
\begin{subequations}
    \label{eq:BIC-props}
    \begin{align}
        \hat H\,\hat\sigma^{(r)}_-\ket{\Psi}&=E\,\hat\sigma^{(r)}_-\ket{\Psi},\label{eq:descent}\\
        \hat{\mathbf E}^{(+)}(z_r)\ket{\Psi}&=0,\label{eq:nodes}\\
        \textstyle\sum_{r=1}^{N}e^{i\phi_{r1}}\,\hat\sigma^{(r)}_-\ket{\Psi}&=\hat J\ket{\Psi}=0 .
        \label{eq:dark-M}
    \end{align}
\end{subequations}

\medskip

\noindent\textbf{Proof.}
Since $\ket\Psi$ is an eigenstate of $\hat H$, it is stationary, hence its photonic amplitude outside the chain has a norm independent of $x$. Since $\ket\Psi$ is normalizable, this amplitude must vanish, so $\hat a_\eta(x)\ket\Psi=0$ for $x<z_1$ and $x>z_N$. With this boundary condition, the field inside the chain follows from the emission of each atom and its free propagation between atoms. Inserting this field into the equation of motion of each atom, the states $\hat\sigma^{(r)}_-\ket\Psi$ satisfy the recursion (Appendix~\ref{app:darkM})
\begin{align}
    (\hat H-E)\hat\sigma^{(r)}_-\ket\Psi&={}\hbar\gamma\,(1-2\hat n_r)
    \notag\\
    &\times\sum_{s<r}e^{i\phi_{rs}}
    \sin\Big[\frac{(\hat H-E)\,\tau_{rs}}{\hbar}\Big]\hat\sigma^{(s)}_-\ket\Psi .
    \label{eq:recursion}
\end{align}
Its right-hand side vanishes for $r=1$. If $(\hat H-E)\hat\sigma^{(s)}_-\ket\Psi=0$ for all $s<r$, then $\sin[(\hat H-E)\tau_{rs}/\hbar]\,\hat\sigma^{(s)}_-\ket\Psi=0$, and the right-hand side also vanishes for $r$. By induction, $(\hat H-E)\hat\sigma^{(r)}_-\ket\Psi=0$ for every $r$, which is Eq.~\eqref{eq:descent}. From this result and the equation of motion of each atom, $\sum_s e^{i\phi_{rs}}\hat\sigma^{(s)}_-\ket\Psi=0$ (Appendix~\ref{app:darkM}). The field at atom $r$ is proportional to this sum and therefore vanishes, which is Eq.~\eqref{eq:nodes}. Moreover, the sum equals $e^{i\phi_{r1}}\hat J\ket\Psi$, so $\hat J\ket\Psi=0$, which is Eq.~\eqref{eq:dark-M}. \hfill$\square$

\medskip
By Eq.~\eqref{eq:descent}, removing an excitation from any atom of a BIC leaves either zero or a BIC of $M-1$ excitations with the same eigenvalue. By Eq.~\eqref{eq:nodes}, the trapped field vanishes at every atom. Therefore, the trapped light does not drive any atom. Equation~\eqref{eq:dark-M} is the vectorial dark condition. It is a set of $\binom N{M-1}$ linear equations on the atomic amplitudes, one for each configuration with $M-1$ excited atoms. For $M=1$ the set is the scalar dark condition Eq.~\eqref{eq:dark-condition}.

Equation~\eqref{eq:dark-M} coincides with the condition that defines the dark states in the Markovian limit. In that limit the coherent exchange between atoms, proportional to $\sin\phi_{ij}$, vanishes under the Bragg condition, and the dissipation is governed by the single collective jump operator $\sqrt{\gamma}\,\hat J$. Hence, any atomic state $\ket\psi$ is dark if and only if $\hat J\ket\psi=0$~\cite{Dicke1954}, and $\ker\hat J$ is the decoherence-free subspace of the chain~\cite{Paulisch2016,Holzinger2022}. In the non-Markovian regime, the identification of the BICs with these dark states was made for $M=1$ in Refs.~\cite{Dinc2019,Facchi2016,Magnifico2025}, and trapping of two excitations was observed numerically for $N=4$ and $M=2$ in Ref.~\cite{ArranzRegidor2025}.

\subsection{Atomic determination and dimension of the dark subspace}
\label{sec:dimension}

According to Theorem~2, the atomic part of every BIC with $M$ excitations lies in $\ker\hat J$, the Markovian dark subspace of the atomic states with $M$ excitations. This alone does not fix the number of BICs, because the delay could allow two different BICs with the same atomic part and different photonic components, or BICs with no atomic part at all, trapped entirely in the field. Either case would make the dimension of $\mathcal D_M$ larger than that of the Markovian dark subspace. Neither case occurs by the following theorem.

\medskip
\noindent\textbf{Theorem 3 (Atomic determination).}
Every BIC has a zero eigenvalue, and the only BIC without an atomic part is the zero vector. Hence, $\mathcal D_M$ is a linear space, and the map $\mathcal P$, which assigns to each BIC its atomic part, is linear and injective, with an image in $\ker\hat J\cap\mathcal A_M$, where $\mathcal A_M$ is the space of atomic states with $M$ excitations and no photons.
\medskip

\noindent\textbf{Proof.}
First, we show by induction on $M$ that a BIC with a vanishing atomic part is the zero vector. For $M=0$ this is immediate. Assume that in $\mathcal H_{M-1}$, every BIC with a vanishing atomic part is the zero vector. If the atomic part of $\ket\Psi$ vanishes, so does the atomic part of each $\hat\sigma^{(r)}_-\ket\Psi$. By Eq.~\eqref{eq:descent}, each $\hat\sigma^{(r)}_-\ket\Psi$ is either the zero vector or a BIC in $\mathcal H_{M-1}$ with a vanishing atomic part. By the induction hypothesis, $\hat\sigma^{(r)}_-\ket\Psi=0$ for every $r$. Then $\ket\Psi$ contains no excited atom, and by Eq.~\eqref{eq:nodes} $\hat H_{\rm int}\ket\Psi=0$. Hence, $\ket\Psi$ is an $M$-photon eigenstate of the free field, which is not normalizable unless $\ket\Psi=0$.

Second, any nonzero BIC has a nonzero atomic component. Hence, it has a nonzero amplitude for some configuration $K$ of $M$ excited atoms with no photons. Removing the $M$ excitations of the configuration $K$ by Eq.~\eqref{eq:descent} leaves a nonzero multiple of $\ket{G^{(N)},\{0\}}$, an eigenstate with eigenvalue $E$. Since $\hat H\ket{G^{(N)},\{0\}}=0$, $E=0$. All BICs then share the eigenvalue $E=0$, so their linear combinations are again BICs, and $\mathcal D_M$ is a linear space. The map $\mathcal P$ is linear. By the first part, if the atomic part of a BIC is the zero vector, the BIC is also the zero vector, so the kernel of $\mathcal P$ contains only the zero vector. Hence, two BICs with the same atomic part coincide, and $\mathcal P$ is injective. Finally, its image lies in $\ker\hat J$ by Eq.~\eqref{eq:dark-M} (Appendix~\ref{app:darkM}). \hfill$\square$

\medskip
Hence, the photonic components of a BIC are fixed by its atomic part. Since $\hat J$ differs from the collective lowering operator $\sum_r\hat\sigma^{(r)}_-$ only by the signs $e^{i\phi_{r1}}$, $\hat J$ maps $\mathcal A_M$ onto $\mathcal A_{M-1}$ for $M\le N/2$, so that $\dim(\ker\hat J\cap\mathcal A_M)=\binom NM-\binom N{M-1}$. Therefore, by Theorem~3,
\begin{equation}
    \dim\mathcal D_M\le\dim\big(\ker\hat J\cap\mathcal A_M\big) = \binom{N}{M}-\binom{N}{M-1}
    \label{eq:dim-bound}
\end{equation}
for $M\le N/2$, and $\mathcal D_M=\{0\}$ for $M>N/2$ (Appendix~\ref{app:darkM}). Thus, even in the presence of delay, no state can keep more than $N/2$ excitations trapped, consistent with the absence of population above $N/2$ excitations observed numerically for $N\le8$ in Ref.~\cite{Capurso2026}. Initial states above half filling can still trap population in lower sectors~\cite{Carmele2020,AlvarezGiron2024}.

\subsection{Completeness of the dark subspace and the Rumer basis}
\label{sec:rumer}
\label{sec:darkspace}

The bound~\eqref{eq:dim-bound} does not imply that every Markovian dark state is the atomic part of a BIC. Some Markovian dark states might have no BIC with that atomic part, in which case delay would remove them from the dark subspace. To rule out this possibility, we explicitly construct enough linearly independent BICs to saturate the bound~\eqref{eq:dim-bound}.

Let $\kappa=\{\kappa_1,\dots,\kappa_M\}$ be a set of $M$ disjoint pairs of atoms, $\kappa_s=(i_s,j_s)$ with $i_s>j_s$, and
\begin{equation}
    \ket{\Pi_\kappa}\equiv\prod_{s=1}^{M}\hat B^\dagger_{\kappa_s}
    \ket{G^{(N)},\{0\}} .
    \label{eq:rumer-state}
\end{equation}
Since the BCOs commute (Sec.~\ref{sec:algebra}), $\ket{\Pi_\kappa}$ does not depend on the order of the factors, and by Theorem~1 it is a BIC with $M$ excitations. For $M>N/2$ no such set exists.

The family of all $\ket{\Pi_\kappa}$ is not linearly independent. For $M=1$, by Eq.~\eqref{eq:biclet-decomposition}, each of its members is a superposition of biclets, and for $M\ge2$ crossing patterns and patterns with an unpaired atom inside a pair satisfy further linear relations. A linearly independent subset is selected by two conditions: no $s,s'$ satisfy $j_s<j_{s'}<i_s<i_{s'}$ (no crossing) and no unpaired atom lies inside a pair. The first is the rule of Rumer for states without unpaired spins~\cite{Rumer1932}, which underlies the valence-bond basis of quantum chemistry and spin models~\cite{BeachSandvik2006}, and the second follows from its extension by Pauling to states with unpaired spins~\cite{Pauling1933}. Although the selection relies on both works, we refer to the patterns that satisfy both conditions simply as Rumer patterns, and to the corresponding states and basis as Rumer states and the Rumer basis. The number of Rumer patterns is
\begin{equation}
    \#\{\kappa\ \text{Rumer}\}=\binom NM-\binom N{M-1},
    \label{eq:rumer-count}
\end{equation}
and their atomic parts are linearly independent~\cite{Rumer1932,Pauling1933}.

\medskip
\noindent\textbf{Theorem 4 (Rumer basis).}
Every dark state with $M$ excitations is a linear combination of products of $M$ BCOs on disjoint pairs. The Rumer states $\ket{\Pi_\kappa}$ form a basis of the dark subspace,
\begin{equation}
    \dim\mathcal D_M=\binom NM-\binom N{M-1},\qquad M\le N/2,
    \label{eq:dim}
\end{equation}
for every $\gamma\tau$, and the map $\mathcal P$ of Theorem~3 is an isomorphism of $\mathcal D_M$ onto the Markovian dark subspace $\ker\hat J\cap\mathcal A_M$. Every Markovian dark state is the atomic part of exactly one BIC.
\medskip

\noindent\textbf{Proof.}
Each Rumer state is a BIC by Theorem~1. Since a linear relation among the states $\ket{\Pi_\kappa}$ would also hold among their atomic parts, the Rumer states are linearly independent. Their number, Eq.~\eqref{eq:rumer-count}, equals the upper bound Eq.~\eqref{eq:dim-bound}, so they span $\mathcal D_M$ and Eq.~\eqref{eq:dim} holds. The injective map $\mathcal P$ then acts between spaces of equal dimension, so it is also surjective (Appendix~\ref{app:darkM}). \hfill$\square$

\medskip
For $M=1$, by the condition that no unpaired atom lies inside a pair, the Rumer states are  the $N-1$ biclets, Eq.~\eqref{eq:biclet}. In this case the expansion of a BIC with atomic amplitudes $a^{(r)}$ has the closed form
\begin{equation}
    \ket{\psi}=\sum_{m=1}^{N-1} c_m \ket{\beta_m},
    \label{eq:biclet-expansion}
\end{equation}
with $c_m=-\sum_{r=1}^{m}e^{i\phi_{m+1,r}}\,a^{(r)}$. This follows from the decomposition relation Eq.~\eqref{eq:biclet-decomposition} and the dark condition Eq.~\eqref{eq:dark-condition}.

We highlight that the Rumer basis is nonorthogonal. Two Rumer states can overlap through shared atoms and segments, where their photonic clouds overlap. In the Markovian limit, the clouds vanish, and $\ket{\Pi_\kappa}$ becomes a product of two-atom singlet-like states, which span the decoherence-free subspace~\cite{Paulisch2016}. Because the atomic parts do not depend on the delay, by Theorem~4, the delay enters only through the overlaps between Rumer states, from which we construct the Gram matrix of Sec.~\ref{sec:gram} to define the projector onto $\mathcal D_M$ in Sec.~\ref{sec:projector}.


\section{Projector onto the dark subspace}
\label{sec:projector}

Since the Rumer basis of Sec.~\ref{sec:dark} is not orthogonal, the projector onto $\mathcal D_M$ requires the Gram matrix $G^{(M)}_{\kappa\lambda}=\braket{\Pi_\kappa}{\Pi_\lambda}$, which is the delay-dependent metric of $\mathcal D_M$. The Gram matrix of a set of vectors is the matrix of their overlaps. It is Hermitian, and it is positive-definite if and only if the vectors are linearly independent. We construct it for one excitation and then show that the $M$-excitation Gram matrix follows from it.

\subsection{Gram matrix}
\label{sec:gram}

\paragraph*{One excitation.}
For two pairs $(i,j)$ and $(k,l)$, the overlap of the two BICs is $G_{ij,kl}$, Eq.~\eqref{eq:G} (Sec.~\ref{sec:algebra}). The biclets $\ket{\beta_r}$ and $\ket{\beta_{r\pm1}}$ share one atom and their segments touch only at a point, so they are nonorthogonal, while any other two biclets share neither atoms nor segments and are orthogonal. Hence the Gram matrix of the biclets, $\braket{\beta_r}{\beta_s}$, is the tridiagonal Toeplitz matrix
\begin{equation}
    G^{(M=1)}_{rs}=(2+\gamma\tau)\,\delta_{rs}-e^{i\phi}\,\delta_{|r-s|,1},
    \label{eq:gram-adjacent}
\end{equation}
with $r,s=1,\dots,N-1$ and eigenvalues $\epsilon^{(0)}_k+\gamma\tau>0$, with $\epsilon^{(0)}_k=2-2\cos(k\pi/N)$ and $k=1,\dots,N-1$. Since all its eigenvalues are positive, this matrix is positive definite, and the biclets are linearly independent for every $\gamma\tau\ge0$.

\paragraph*{$M$ excitations.}
Consider two Rumer states $\ket{\Pi_\kappa}$ and $\ket{\Pi_\lambda}$, where $\kappa=\{\kappa_1,\dots,\kappa_M\}$ and $\lambda=\{\lambda_1,\dots,\lambda_M\}$ are Rumer patterns with pairs $\kappa_s=(i_s,j_s)$ and $\lambda_t=(k_t,l_t)$, $s,t=1,\dots,M$. Their overlap follows from the commutator~\eqref{eq:commutator}. Since the pairs of a Rumer state are disjoint, the operator $\hat\Lambda$ of Eq.~\eqref{eq:Lambda} does not contribute. Therefore each commutator becomes the single-excitation overlap $G_{\kappa_s,\lambda_t}\equiv G_{i_sj_s,k_tl_t}$ of Eq.~\eqref{eq:G} (Appendix~\ref{app:permanent}). The overlap of two Rumer states is the permanent of the $M\times M$ matrix of the single-excitation overlaps of their pairs,
\begin{equation}
    \begin{aligned}
    G^{(M)}_{\kappa\lambda} = \braket{\Pi_\kappa}{\Pi_\lambda} &=\sum_{\pi\in S_M}\prod_{s=1}^{M}G_{\kappa_s,\lambda_{\pi(s)}}\\
    &=\operatorname{perm}\big[G_{\kappa_s,\lambda_t}\big],
    \end{aligned}
    \label{eq:gram-M}
\end{equation}
with $S_M$ the set of the $M!$ permutations. 

If the pairs of $\kappa$ share neither atoms nor segments, $G_{\kappa_s,\kappa_{s'}}=0$ for $s\neq s'$ and, by Eq.~\eqref{eq:gram-M}, the squared norm of $\ket{\Pi_\kappa}$ is the product of the squared norms of its pairs,
\begin{equation}
    \braket{\Pi_\kappa}{\Pi_\kappa}=\prod_{s=1}^{M}\big(2+\gamma\tau_{\kappa_s}\big),
    \label{eq:gram-factor}
\end{equation}
where $\tau_{\kappa_s}$ is the delay of the pair $\kappa_s$. Such a state describes $M$ nonoverlapping two-atom BICs.
\medskip

\subsection{Projector}
\label{sec:proj}
Let $\{\ket{\Pi_\kappa}\}$ be the Rumer basis, where $\kappa$ runs over the $d_M=\binom NM-\binom N{M-1}$ Rumer patterns Eq.~\eqref{eq:dim}, and let $G\equiv G^{(M)}$ be its $d_M\times d_M$ Gram matrix, with rows and columns labeled by the patterns. For $M=1$ each pattern is a single pair of neighboring atoms, $\kappa=\{(r+1,r)\}$, and the Rumer basis is the biclet basis, $\ket{\Pi_\kappa}=\ket{\beta_r}$, $r=1,\dots,N-1$. 
The orthogonal projector onto $\mathcal D_M$ is
\begin{equation}
    \hat P_{\mathcal D_M} = \sum_{\kappa,\lambda}\ket{\Pi_\kappa}\big(G^{-1}\big)_{\kappa\lambda}\bra{\Pi_\lambda} .
    \label{eq:P-derived}
\end{equation}
Indeed, $\hat P_{\mathcal D_M}\ket{\Pi_\mu}=\sum_\kappa\ket{\Pi_\kappa}(G^{-1}G)_{\kappa\mu}=\ket{\Pi_\mu}$, so $\hat P_{\mathcal D_M}$ acts as the identity on $\mathcal D_M$. It annihilates every state orthogonal to $\mathcal D_M$, and it is Hermitian because $G$ is.

The probability that all $M$ excitations of an initial state $\ket\psi$ remain trapped at long times is its weight on $\mathcal D_M$,
\begin{equation}
    F = \bra\psi\hat P_{\mathcal D_M}\ket\psi = \sum_{\kappa,\lambda}v^*_\kappa\big(G^{-1}\big)_{\kappa\lambda}v_\lambda, 
    \label{eq:trapped-fraction}
\end{equation}
with $v_\kappa\equiv\braket{\Pi_\kappa}{\psi}$. For an atomic initial state, only the atomic part of $\ket{\Pi_\kappa}$ contributes to $v_\kappa$, so that the delay enters $F$ only through $G^{-1}$. The field components outside the array have zero projection onto $\mathcal D_M$, hence light incident from outside cannot populate $\mathcal D_M$ in its own excitation sector, unless the Hamiltonian is modulated in time~\cite{Magnifico2025}. In the Markovian limit, $\hat P_{\mathcal D_M}$ becomes the orthogonal projector onto $\ker\hat J\cap\mathcal A_M$. 

For $M=1$ the inverse of the biclet Gram matrix~\eqref{eq:gram-adjacent} is known in closed form (Appendix~\ref{app:gram1}),
\begin{small}
\begin{equation}
    \big(G^{-1}\big)_{rs} =\frac{e^{i\phi_{rs}} \sinh\big[\theta\min(r,s)\big] \sinh\big[\theta\big(N-\max(r,s)\big)\big]}{\sinh\theta\sinh(N\theta)},
    \label{eq:Ginv-closed}
\end{equation}
\end{small}
with
\begin{equation}
    \cosh\theta=1+\frac{\gamma\tau}{2},
    \qquad e^{-\theta}=\tanh \left[\frac{1}{4}\ln \left(1+\frac{4}{\gamma\tau}\right)\right].
\label{eq:theta_g}
\end{equation}
Since the biclet Gram matrix~\eqref{eq:gram-adjacent} is tridiagonal, Eq.~\eqref{eq:Ginv-closed} is the lattice Green's function of the screened Poisson equation, with $\gamma \tau$ playing the role of the squared screening constant. It decays as $e^{-\theta|r-s|}$, with screening length $1/\theta\simeq(\gamma\tau)^{-1/2}$ for $\gamma\tau\ll1$, which recovers the power law of the correlation length found in Ref.~\cite{Vera2026}. The trapping probability at half filling depends on the same variable $e^{-\theta}$ (Sec.~\ref{sec:scaling}). For $M\ge2$ no closed form of $G^{-1}$ is known, and $G^{(M)}$ is inverted numerically.

\begin{figure*}[t!]
    \centering
    \includegraphics[width=\textwidth]{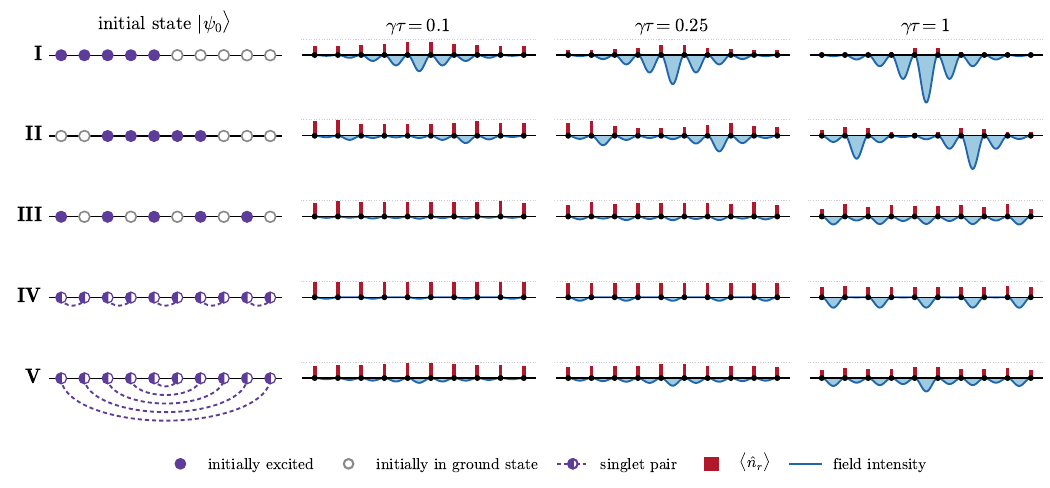}
    \caption{Trapped states in the dark subspace $\mathcal D_5$ of a chain of $N=10$ atoms, for five different initial states and $\phi=2n\pi$. Left column: initial states $\ket{\psi_0}$, with the excitations in the atoms and the field in vacuum, which are then projected onto the dark subspace. Open (filled) circles mark atoms initially in the ground (excited) state; e.g., in (I) the first five atoms are initially excited. Half-filled circles joined by a dashed arc represent a pair of atoms initially in the singlet state $\hat S^\dagger_{i,j}\ket{G^{(10)},\{0\}}$, with $\hat S^\dagger_{i,j}=(\hat\sigma^{(i)}_+-\hat\sigma^{(j)}_+)/\sqrt{2}$; e.g., in (IV) $\ket{\psi_0}=\prod_{p=0}^{4}\hat S^\dagger_{2p+2,2p+1}|G^{(10)},\{0\}\rangle$. Columns $\gamma\tau=0.1$, $0.25$ and $1$: normalized trapped states $\hat P_{\mathcal D_5}\ket{\psi_0}/\sqrt F$, where $F$ is the trapping probability, Eq.~\eqref{eq:trapped-fraction}. Red bars (up): probability $\langle\hat n_r\rangle$ that the $r$th atom is excited. Dotted lines: probability $1/2$, the value of every bar in the Markovian limit. Blue curve (down): field intensity $I(x)$, Eq.~\eqref{eq:I-general}, in units of $I_0/\gamma\tau$, with $I_0=2\pi\epsilon_0c\,\gamma|\mathcal E_0|^2|\hat{\mathbf e}_0|^2$, drawn schematically with one lobe per segment instead of the $2n$ half-wavelengths of the standing wave. For $\gamma\tau=0.1$, $0.25$ and $1$, the trapping probabilities are $F=0.022$, $2.5\times10^{-3}$, $1.7\times10^{-5}$ in (I); $0.064$, $0.019$, $5.9\times10^{-4}$ in (II); $0.097$, $0.055$, $0.010$ in (III); $0.78$, $0.56$, $0.13$ in (IV); and $0.38$, $0.16$, $0.019$ in (V).}    
    \label{fig:trapped}
\end{figure*}


\section{Projection and preparation of dark states}
\label{sec:examples}

We now apply projector~\eqref{eq:P-derived} to a chain of $N=10$ atoms under the Bragg condition, $\phi=2n\pi$. We consider two problems as examples: computing the trapped state obtained from a given initial state with $M=5$ excitations (Sec.~\ref{sec:ex-projection}) and computing the initial atomic state that prepares a given dark state with $M=1$ and $M=2$ (Sec.~\ref{sec:ex-preparation}).

For an initial state $\ket{\psi_0}$ with all the excitations in the atoms and the field in vacuum, the trapped state is
\begin{equation}
    \hat P_{\mathcal D_M}\ket{\psi_0}=\sum_\kappa c_\kappa\ket{\Pi_\kappa}, \qquad c=G^{-1}v ,
    \label{eq:trapped-state}
\end{equation}
with $v_\kappa=\braket{\Pi_\kappa}{\psi_0}$ and squared norm $F$, Eq.~\eqref{eq:trapped-fraction}.
From the normalized trapped state, $\hat P_{\mathcal D_M}\ket{\psi_0}/\sqrt F$, we compute the probability $\langle\hat n_r\rangle$ that atom $r$ is excited and the field intensity $I(x)$, Eq.~\eqref{eq:I-general} (Appendix~\ref{app:intensity}).

\begin{figure*}[t]
    \centering
    \includegraphics[width=\textwidth]{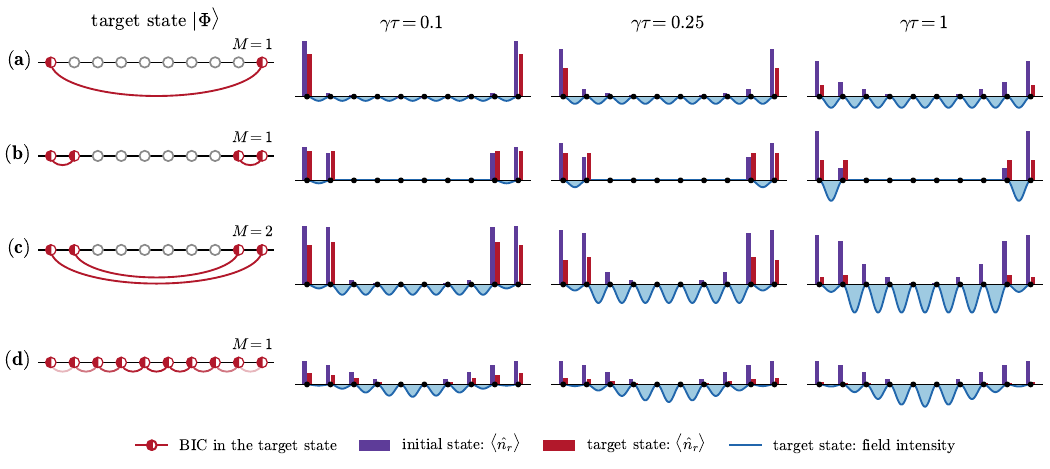}
    \caption{Preparation of target dark states in a chain of $N=10$ atoms. Left column: target states $\ket\Phi$, with $M$ excitations. Arcs join the atoms of each BIC, and in (d) the opacity of each arc is proportional to its weight. 
    (a) BIC between the end atoms that spans the chain. 
    (b) One excitation shared between the BICs of the two end pairs. 
    (c) Two nested BICs between the end registers $\{1,2\}$ and $\{9,10\}$.
    (d) Single-excitation dark state with the largest photonic weight. 
    Purple bars: probability $\langle\hat n_r\rangle$ that the $r$th atom is excited in the initial atomic state that prepares $\ket\Phi$. 
    Red bars: the same for the target state. 
    Blue curve (down): field intensity of the target state, in units of $I_0/\gamma\tau$, drawn schematically with one half-wavelength per segment. 
    For $\gamma\tau=0.1$, $0.25$ and $1$, the trapping probabilities are $F=0.63$, $0.36$, $0.11$ in (a); 
    $0.95$, $0.88$, $0.60$ in (b); 
    $0.40$, $0.13$, $0.011$ in (c); 
    and $0.49$, $0.28$, $0.089$ in (d).}
    \label{fig:preparation}
\end{figure*}


\subsection{Projection of an initial state}
\label{sec:ex-projection}

For initial $M=5$ excitations and $N=2M$ atoms, the Rumer basis consists of $\binom{10}{5}-\binom{10}{4}=42$ noncrossing pairings of the ten atoms, in which every atom belongs to a pair.

Figure~\ref{fig:trapped} shows the trapped states for five initial states. States (I)--(III) are products with five excited atoms: a block at one end of the chain, a block in its center, and an alternating configuration. States (IV) and (V) are the atomic parts of two Rumer states, one in which all BICs are biclets and one with nested pairs, respectively, and are therefore dark in the Markovian limit. We refer to (IV) as the all-biclet state and to its pairing as the all-biclet pairing.

In the Markovian limit, where the dark states are purely atomic, the dark subspace with $N=2M$ is equivalent to the sector of total spin zero. Hence, $\langle\hat n_r\rangle=1/2$ for every dark state. Each configuration of five excited atoms is trapped with a probability $F$ equal to its weight in the dark subspace. By permutation symmetry, the $\binom{10}{5}=252$ configurations have the same weight, and, since the dark subspace has dimension $42$, each configuration is trapped with $F=42/252=1/6$, while (IV) and (V) are trapped completely, $F=1$.

The delay breaks this permutation symmetry.  For (I) and (II), the trapped excitation concentrates at the boundaries between the initially excited and unexcited atoms. The field is strongest there, and the atoms next to these boundaries have the largest excitation probability, whereas the atoms far from them lose most of their excitation. For (I) at $\gamma\tau=1$, most of the trapped excitation is in the field and is concentrated in the center of the chain. In the alternating configuration (III), the field intensity alternates from one segment to the next, changing by a factor of approximately two. The trapping probability decreases with the delay in all cases, but at very different rates; at $\gamma\tau=1$, $F=1.7\times10^{-5}$ for (I), $F=5.9\times10^{-4}$ for (II), and $F=0.010$ for (III).

In (IV), the field is confined to the segments inside each pair, and the trapping probability is close to the probability of ending in its own Rumer state, $F\simeq(1+\gamma\tau/2)^{-5}$, as for five independent biclets, each trapped with probability $1-P_{\rm ph}=1/(1+\gamma\tau/2)$ [Eq.~\eqref{eq:Pph}], that is, $F=0.13$ at $\gamma\tau=1$. In (V), the long pairs carry long photonic clouds, which overlap across the chain, and $F$ decreases much faster, to $F=0.019$ at $\gamma\tau=1$. Thus, retardation strongly penalizes long-range pairings.

The trapped state~\eqref{eq:trapped-state} is the component of $\ket{\psi_0}$ that retains all $M$ excitations. The remainder of the initial state emits at least one photon, and part of it can still be trapped in a dark subspace with fewer excitations. The population of the lower manifolds is beyond the scope of this study.


\subsection{Preparation of a target dark state}
\label{sec:ex-preparation}

We now consider the inverse problem: given a target dark state $\ket\Phi$ in $\mathcal D_M$, we look for the initial state, with the excitations in the atoms and the field in vacuum, whose trapped state is $\ket\Phi$. We write the target state in the Rumer basis,
\begin{equation}
    \ket\Phi=\sum_\kappa d_\kappa\ket{\Pi_\kappa},\qquad d^\dagger G\,d=1,
    \label{eq:target}
\end{equation}
and require $\hat P_{\mathcal D_M}\ket{\psi_0}=\alpha\ket\Phi$ with the largest possible $|\alpha|$, since $F=|\alpha|^2$ is the probability of preparing the target state. By Eq.~\eqref{eq:trapped-state}, this condition reads $G^{-1}v=\alpha\,d$, that is, $v=\alpha\,G\,d$. 

Since the field of $\ket{\psi_0}$ is in vacuum, only the atomic part $\ket{\Pi^{\rm at}_\kappa}$ of each Rumer state contributes to
$v_\kappa=\braket{\Pi_\kappa}{\psi_0}$. We decompose
\begin{equation}
    \ket{\psi_0}=\sum_\lambda a_\lambda\ket{\Pi^{\rm at}_\lambda}+\ket{\psi_\perp},
\end{equation}
where $\ket{\psi_\perp}$ is orthogonal to $\ker\hat J\cap\mathcal A_M$, and therefore to every Rumer state. 
Then $v=G_0\,a$, where $(G_0)_{\kappa\lambda}=\braket{\Pi^{\rm at}_\kappa}{\Pi^{\rm at}_\lambda}$ is the Gram matrix~\eqref{eq:gram-M} at $\gamma\tau=0$. From $v=\alpha\,G\,d$, the atomic coefficients are $a=\alpha\,G_0^{-1}G\,d$, and
\begin{equation}
    \ket{\psi_0}=\alpha\sum_\lambda\big(G_0^{-1}G\,d\big)_\lambda
    \ket{\Pi^{\rm at}_\lambda}+\ket{\psi_\perp}.
    \label{eq:prep}
\end{equation}
The component $\ket{\psi_\perp}$ does not contribute to the trapped state. Since $\hat P_{\mathcal D_M}\ket{\psi_0}=\alpha\ket\Phi$, the trapping probability is $F=|\alpha|^2$, and from the normalization of $\ket{\psi_0}$,
\begin{equation}
    F=\frac{1-\lVert\psi_\perp\rVert^2}{d^\dagger G\,G_0^{-1}G\,d}
    \label{eq:Fprep}
\end{equation}
which is largest for $\ket{\psi_\perp}=0$, the case we consider from now on.

Figure~\ref{fig:preparation} shows four targets for $N=10$. Targets (a), (b), and (d) have $M=1$, and their initial states and trapping probabilities are expressed in closed form (Appendix~\ref{app:preparation}). Target (c) has $M=2$ and is computed numerically.

Target (a) is the single BIC whose field fills the chain, $\ket\Phi\propto\hat B^\dagger_{N,1}| G^{(N)},\{0\}\rangle $. Its initial state is
\begin{equation}
    \ket{\psi_0}\propto\Big[\hat\sigma^{(N)}_+-\hat\sigma^{(1)}_+
    +\frac{\gamma\tau}{2}\sum_{r=1}^{N}(2r-N-1)\,\hat\sigma^{(r)}_+\Big]
    | G^{(N)},\{0\}\rangle .
    \label{eq:prep-bell}
\end{equation}
With the linear ramp of order $\gamma\tau$ on the inner atoms, the trapped field is spread uniformly along the chain. For large $N$, by Eq.~\eqref{eq:F-bell}, $F\approx12/(N^2\gamma\tau)$. A single long BIC entangles distant atoms with a probability that decreases with their distance.

Target (b) shares one excitation between the BICs of the two end pairs, $\ket\Phi\propto(\hat B^\dagger_{2,1}+\hat B^\dagger_{N,N-1}) | G^{(N)},\{0\}\rangle $. Its initial state is the sum of the atomic part of the target 
and that of the BIC between the end atoms, $\hat B^\dagger_{N,1}$, the latter with weight $\gamma\tau$,
\begin{equation}
    \ket{\psi_0}\propto\big[(1+\gamma\tau)(\hat\sigma^{(N)}_+-\hat\sigma^{(1)}_+)
    +\hat\sigma^{(2)}_+-\hat\sigma^{(N-1)}_+\big] |G^{(N)},\{0\}\rangle,
\end{equation}
and $F=(2+\gamma\tau)/[2+2\gamma\tau+(\gamma\tau)^2]$. Target (b) entangles the end registers $\{1,2\}$ and $\{N-1,N\}$, whereas (a) entangles the end atoms $1$ and $N$, so the two targets are not equivalent. However, both share one excitation between the ends of the chain, and (b), which stores the field in two short segments, is prepared much more efficiently at $\gamma\tau=1$ ($F=0.60$, compared with $F=0.11$ in (a)).

Target (c) consists of two nested BICs, $\ket\Phi\propto\hat B^\dagger_{N,1}\hat B^\dagger_{N-1,2}| G^{(N)},\{0\}\rangle $. This product is a BIC by Theorem~1 but not a Rumer state, since the atoms $3$ to $N-2$ lie inside its pairs. The two photonic clouds overlap along the chain, and $F$ drops to $0.011$ at $\gamma\tau=1$, an order of magnitude lower than (a).

Target (d) is the single-excitation dark state with the largest photonic weight (Appendix~\ref{app:preparation}). Its field carries a fraction $\gamma\tau/(\epsilon+\gamma\tau)$ of the excitation, with $\epsilon=2-2\cos(\pi/N)$, which is $91\%$ at $\gamma\tau=1$.
The initial state is the atomic part of the target itself, which is the same for every $\gamma\tau$, and $F=\epsilon/(\epsilon+\gamma\tau)\approx\pi^2/(N^2\gamma\tau)$ for large $N$.

Because $\alpha=\braket{\Phi}{\psi_0}=\braket{\Phi^{\rm at}}{\psi_0}$, where $\ket{\Phi^{\rm at}}$ is the atomic part of the target, the trapping probability is limited by the photonic content of the target.  From Eq.~\eqref{eq:Fprep} and the Cauchy--Schwarz inequality (Appendix~\ref{app:preparation}),
\begin{equation}
    F\le\braket{\Phi^{\rm at}}{\Phi^{\rm at}}=d^\dagger G_0\,d
    \label{eq:Fbound}
\end{equation}
for any target. The right-hand side is the probability that the field of the target is in vacuum, and an initial state without photons cannot trap more than this probability. The more photonic the target, the lower the bound, so retardation makes targets that store much of their excitation in the field costly to prepare from the atoms. Target (d) saturates this bound. Its coefficients form an eigenvector of $G_0$, and hence of $G=G_0+\gamma\tau\,\hat{1}$, so by Eq.~\eqref{eq:prep}, $\ket{\psi_0}\propto\ket{\Phi^{\rm at}}$, for which the Cauchy--Schwarz inequality becomes an equality.



\section{Trapped field and delay sensitivity}
\label{sec:sc-field}

\begin{figure}[t!]
    \centering
    \includegraphics[width=\linewidth]{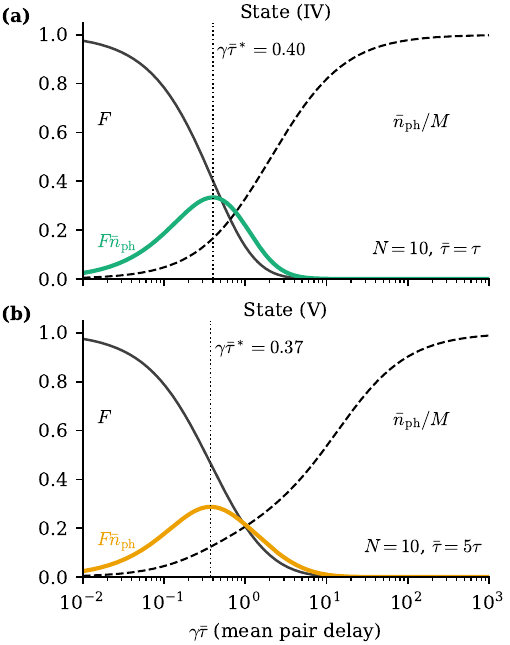}
    \caption{Trapping probability $F$ (solid gray), mean number of photons per excitation in the normalized trapped state, $\bar n_{\rm ph}/M$ (dashed), with $\bar n_{\rm ph}$ given by Eq.~\eqref{eq:nph}, and mean number of photons trapped together with all the excitations, $F\bar n_{\rm ph}$ (color), as a function of the mean pair delay $\gamma\bar\tau$ for $N=10$, $M=5$ and $\phi=2n\pi$. (a) All-biclet state (IV), with $\bar\tau=\tau$. (b) Nested pairs (V), with $\bar\tau=N\tau/2$. The dotted line marks the delay $\gamma\bar\tau^*$ that maximizes $F\bar n_{\rm ph}$, which is the inflection point of $F$ on the logarithmic axis.}
    \label{fig:field}
\end{figure}

We quantify the field component of BICs with the mean number of photons in the normalized trapped state, $\bar n_{\rm ph}=\langle\hat N_{\rm ph}\rangle$, where $\hat N_{\rm ph}=\sum_\eta\int d\Delta_\alpha\,\hat a^\dagger_{\alpha,\eta}\hat a_{\alpha,\eta}$. At fixed $\phi$ and with positions measured in units of $d$, the photonic part of each BCO, Eq.~\eqref{eq:BCO}, is proportional to $\sqrt{\gamma\tau}$. Hence a Rumer state decomposes into components with $p$ photons as
\begin{equation}
    \ket{\Pi_\kappa}=\sum_{p=0}^{M}(\gamma\tau)^{p/2}\,|\Pi^{(p)}_\kappa\rangle,
    \label{eq:Pi-photon}
\end{equation}
where $|\Pi^{(p)}_\kappa\rangle$ does not depend on $\gamma\tau$ and $|\Pi^{(0)}_\kappa\rangle=|\Pi^{\rm at}_\kappa\rangle$ is the atomic part. Components with different numbers of photons are orthogonal, $\langle\Pi^{(p)}_\kappa|\Pi^{(p')}_\lambda\rangle=\delta_{pp'}(G_p)_{\kappa\lambda}$, with $G_p$ the Gram matrix of the components with $p$ photons. Therefore the full Gram matrix is a sum of the Gram matrices of the components with $p$ photons, each weighted by $(\gamma\tau)^p$,
\begin{equation}
    G=\sum_{p=0}^{M}(\gamma\tau)^pG_p ,
    \label{eq:G-poly}
\end{equation}
and $G_0$ is the Gram matrix at $\gamma\tau=0$ of Sec.~\ref{sec:ex-preparation}. Since $\hat N_{\rm ph}|\Pi^{(p)}_\lambda \rangle=p\,|\Pi^{(p)}_\lambda\rangle$, by Eq.~\eqref{eq:Pi-photon} the matrix elements of $\hat N_{\rm ph}$ in the Rumer basis are
\begin{align}
    \bra{\Pi_\kappa}\hat N_{\rm ph}\ket{\Pi_\lambda}=&\sum_{p,p'=0}^{M}(\gamma\tau)^{\frac{p+p'}{2}}\,p'\,\braket{\Pi^{(p)}_\kappa}{\Pi^{(p')}_\lambda}\nonumber\\
    =&\sum_{p=0}^{M}p\,(\gamma\tau)^p(G_p)_{\kappa\lambda},
    \label{eq:Nph-p}
\end{align}
where only the terms with $p=p'$ remain by the orthogonality of the components. Since $G_p$ does not depend on $\gamma\tau$ and $\gamma\tau\,\partial_{\gamma\tau}(\gamma\tau)^p=p\,(\gamma\tau)^p$, by Eqs.~\eqref{eq:G-poly} and~\eqref{eq:Nph-p},
\begin{equation}
    \bra{\Pi_\kappa}\hat N_{\rm ph}\ket{\Pi_\lambda}=\gamma\tau\,\frac{\partial G_{\kappa\lambda}}{\partial(\gamma\tau)}.
    \label{eq:Nph-G}
\end{equation}
The unnormalized trapped state of Eq.~\eqref{eq:trapped-state}, $\ket{\psi_{\rm t}}\equiv\hat P_{\mathcal D_M}\ket{\psi_0}=\sum_\lambda c_\lambda\ket{\Pi_\lambda}$, has squared norm $F$; by Eq.~\eqref{eq:Nph-G},
\begin{equation}
    \frac{1}{F}\bra{\psi_{\rm t}}\hat N_{\rm ph}\ket{\psi_{\rm t}}=c^\dagger\left[\frac{\gamma\tau}{F} \frac{\partial G}{\partial(\gamma\tau)}\right]\,c= \bar n_{\rm ph},
    \label{eq:N_mean_norm}
\end{equation}
where $\bar n_{\rm ph}$ is the mean photon number in the normalized trapped state. For an atomic initial state, only the atomic part of the Rumer states enters $v_\kappa=\braket{\Pi_\kappa}{\psi_0}$, so $v$ does not depend on the delay. From Eq.~\eqref{eq:trapped-fraction}, with $\partial G^{-1}/\partial(\gamma\tau)=-G^{-1}[\partial G/\partial(\gamma\tau)]G^{-1}$ and $c=G^{-1}v$,
\begin{align}
    \frac{\partial F}{\partial(\gamma\tau)}=&\,v^\dagger\left[\frac{\partial G^{-1}}{\partial(\gamma\tau)}\right]v\nonumber\\
    =&-v^\dagger G^{-1}\left[\frac{\partial G}{\partial(\gamma\tau)}\right]G^{-1}v\nonumber\\
    =&-c^\dagger\left[\frac{\partial G}{\partial(\gamma\tau)}\right]c .
    \label{eq:dF}
\end{align}
Comparing Eqs.~\eqref{eq:N_mean_norm} and~\eqref{eq:dF},
\begin{equation}
    \bar n_{\rm ph}=-\frac{\gamma\tau}{F}\frac{\partial F}{\partial(\gamma\tau)}=-\frac{\partial\ln F}{\partial\ln(\gamma\tau)} .
    \label{eq:nph}
\end{equation}
The photon content of the trapped state is minus the logarithmic slope of the trapping probability, and no further calculation is needed to obtain it.

To compare initial states with different pairings, we use the mean delay of the pairs of the Rumer state $\kappa$ that the initial state prepares,
\begin{equation}
    \bar\tau=\frac{1}{M}\sum_{(i,j)\in\kappa}\tau_{ij},
    \label{eq:taubar}
\end{equation}
which is $\bar\tau=\tau$ for the all-biclet pairing (IV) and $\bar\tau=N\tau/2$ for the nested pairs (V). At fixed pairing $\bar\tau\propto\tau$ and given that a logarithmic derivative is unchanged by a rescaling of its variable, Eq.~\eqref{eq:nph} holds with $\gamma\tau$ replaced by $\gamma\bar\tau$, which we adopt hereafter as the characteristic dimensionless delay.

Figure~\ref{fig:field} shows $F$, $\bar n_{\rm ph}$ and their product. The trapped state is purely atomic in the Markovian limit and purely photonic at long delay, where $\bar n_{\rm ph}\to M$ and correspondingly $F\sim(\gamma\bar\tau)^{-M}$. The product
\begin{equation}
    F\,\bar n_{\rm ph}=-\frac{\partial F}{\partial\ln(\gamma\bar\tau)}
    \label{eq:trapped-field}
\end{equation}
is the mean number of photons that remain trapped together with all $M$ excitations, and the rate at which $F$ decreases with $\ln(\gamma\bar\tau)$. It vanishes in both limits, because at short delay the dark state has no field and at long delay nothing is trapped, and it is maximal at the inflection point $\gamma\bar\tau^*$ of $F$ on the logarithmic axis, where trapping is most sensitive to the delay. Its integral over $\ln(\gamma\bar\tau)\,\in(-\infty,\infty)$ equals $F_0$, the trapping probability in the Markovian limit.

For the all-biclet state (IV), the trapped state is close to $\ket{\Pi_{\rm IV}}$, the Rumer state of $N/2$ independent biclets, with $F\simeq(1+\gamma\tau/2)^{-N/2}$ (Sec.~\ref{sec:ex-projection}), so that $\bar n_{\rm ph}\simeq M\,P_{\rm ph}$ with $P_{\rm ph}$ of Eq.~\eqref{eq:Pph} for a single segment, and
\begin{equation}
    \gamma\bar\tau^*=\frac{4}{N}, \qquad \big(F\,\bar n_{\rm ph}\big)_{\max}=\Big(1+\frac{2}{N}\Big)^{-(N/2+1)} .
    \label{eq:optimum}
\end{equation}
For $N=10$ these are $\gamma\bar\tau^*=0.4$ and $0.335$ trapped photons, compared with $0.398$ and $0.334$ from the exact projection, in agreement with Fig.~\ref{fig:field}(a). The maximum increases with $N$ and saturates at $1/e$. For nested pairs the optimum is at $N\gamma\bar\tau^*\approx3.7$, that is, $\gamma\bar\tau^*\approx0.37$ for $N=10$, with $0.29$ trapped photons [Fig.~\ref{fig:field}(b)], and this value changes by less than $0.3\%$ between $N=8$ and $N=18$. Both pairings therefore reach their optimum at nearly the same mean pair delay, $\gamma\bar\tau^*\simeq4/N$, which we take as the crossover delay used in Sec.~\ref{sec:scaling}. 

At this delay, each biclet stores its photon with probability $P_{\rm ph}=2/(N+2)$, and the chain stores $\bar n_{\rm ph}=N/(N+2)$ photons, that is, $0.83$ for $N=10$ and one photon for $N\gg1$. For nested pairs, $\bar n_{\rm ph}\approx0.6$ at the optimum for $N=10$ [Fig.~\ref{fig:field}(b)]. A single pair, $N=2$, reaches the maximum at $\gamma\tau^*=2$, where $P_{\rm ph}=1/2$ and half of the excitation is in the field. In longer chains, the maximum moves to smaller delays because $F$ is the product of the trapping probabilities of all pairs. The crossover is therefore set by the chain as a whole, which stores of the order of one photon, while each pair stores much less.

Therefore, storing part of the excitation in the field lowers the trapping probability. Starting from atomic excitations, these protocols keep less than one photon on average trapped together with all the excitations for all the chain lengths studied, and they do so at a mean pair delay that decreases as $1/N$.


\section{Scaling with delay and number of atoms}
\label{sec:scaling}

In this section, we study how the trapping probability depends on the delay and the number of atoms at half filling $M=N/2$ for the extension to $N$ atoms of the initial states (IV) and (V) of Fig.~\ref{fig:trapped}. The Gram matrix~\eqref{eq:gram-M} was evaluated numerically up to $N=18$. The dimension of the Rumer basis grows exponentially with the number of atoms at half filling and each element of the Gram matrix is an $M\times M$ permanent, which motivates the analytical approximations of this section.

When the initial state is the atomic part of a Rumer state $\kappa$, which is trapped with $F=1$ in the Markovian limit, the first-order correction to the trapping probability with respect to the delay is (Appendix~\ref{app:first-order})
\begin{equation}
    F\simeq1-\frac{N\gamma\bar\tau}{4}.
    \label{eq:first-order}
\end{equation}
This is valid as long as the correction is small, $N\gamma\bar\tau\ll1$, and every pair is shorter than the screening length $1/\theta$ of Eq.~\eqref{eq:theta_g}, that is, $(i-j)^2\gamma\tau\ll1$ (Appendix~\ref{app:first-order}). Neither the half filling nor the Rumer rule is used in the derivation, which holds for any set of $M\le N/2$ disjoint pairs, Eq.~\eqref{eq:first-order-app}. Equation~\eqref{eq:first-order} agrees with the projection for both configurations (inset of Fig.~\ref{fig:scaling}). This is the onset of the deviation from Markovian trapping, the upper part of the curves of Fig.~\ref{fig:scaling}, and the full decay of $F$ is given by Eqs.~\eqref{eq:bound-IV} and~\eqref{eq:fit-V} below.

\subsection{Mean pair delay}
\label{sec:sc-adjacent}

\begin{figure}[t!]
    \centering
    \includegraphics[width=\linewidth]{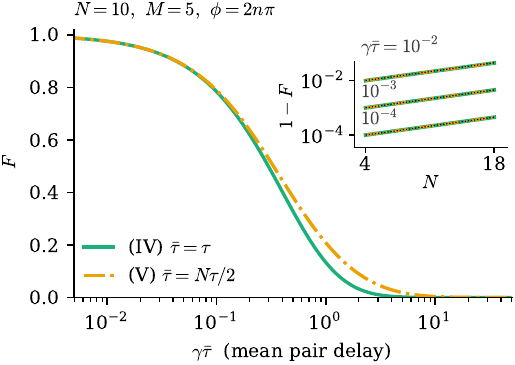}
    \caption{Trapping probability $F$, Eq.~\eqref{eq:trapped-fraction}, as a function of the mean pair delay $\gamma\bar\tau$, Eq.~\eqref{eq:taubar}, for $N=10$, $M=5$ and $\phi=2n\pi$, for the initial states (IV) and (V). Inset: deviation from the Markovian value as a function of $N$, for $4\le N\le18$, at fixed $\gamma\bar\tau=10^{-4}$, $10^{-3}$ and $10^{-2}$, with $M=N/2$.}
    \label{fig:scaling}
\end{figure}

Figure~\ref{fig:scaling} shows the trapping probability of the states (IV) and (V) as a function of the mean pair delay. Despite their very different pairing geometries, both states follow nearly the same curve up to the crossover when plotted against $\gamma\bar{\tau}$. They share the first-order loss of Eq.~\eqref{eq:first-order}, and their crossover delays differ by about $6\%$ for $8\le N\le18$. Beyond the crossover the curves separate, and for $N=10$ their difference reaches $0.075$ at $\gamma\bar\tau\approx1$, where $F_{\rm V}/F_{\rm IV}\approx1.6$. The inset shows that the deviation from the Markovian value grows linearly with $N$ at a fixed $\gamma\bar\tau$, with the same slope for both states. Therefore, the mean delay that a chain tolerates decreases as $1/N$, and the two prepared states respond to it in the same way. The first-order loss depends on the pairing only through $N\gamma\bar\tau$ for any set of disjoint pairs (Appendix~\ref{app:first-order}).

For the all-biclet state this dependence can be written in closed form. The Rumer state $\ket{\Pi_{\rm IV}}$ belongs to $\mathcal D_M$, so the trapping probability is at least the probability of ending in this single state. Its pairs share neither atoms nor segments, so its squared norm factorizes (Eq.~\eqref{eq:gram-factor}) and (Appendix~\ref{app:IV-V})
\begin{equation}
    F_{\rm IV}\ge\Big(1+\frac{\gamma\tau}{2}\Big)^{-N/2}
    =\tanh^{N/2}\left[\frac12\ln\left(1+\frac{4}{\gamma\tau}\right)\right].
    \label{eq:bound-IV}
\end{equation}
The exact projection, which includes the contribution of the other Rumer states, exceeds this bound by less than $2.2\times10^{-3}$ for $N\le18$. For the nested pairs, treating the pairs as independent layers, we find (Appendix~\ref{app:IV-V})
\begin{equation}
    F_{\rm V}\simeq\frac{2\,e^{-N\theta/2}}{1+e^{-N\theta}},
    \label{eq:fit-V}
\end{equation}
with $e^{-\theta}$ given in Eq.~\eqref{eq:theta_g}. Equation~\eqref{eq:fit-V} agrees with the exact projection within $0.025$ for $4\le N\le18$, and within $0.008$ when $N$ is rescaled by a fitted factor $c_N$, which lies between $1.006$ and $1.035$ for $N=4,\dots,18$ and grows monotonically for $N\ge6$ (Appendix~\ref{app:IV-V}). With Eqs.~\eqref{eq:bound-IV} and~\eqref{eq:fit-V} we extend the analysis to chains far beyond the reach of the exact projection, Sec.~\ref{sec:sc-long}.

\subsection{Long chains and the limit of the Markovian description}
\label{sec:sc-long}

\begin{figure}
    \centering
    \includegraphics[width=\linewidth]{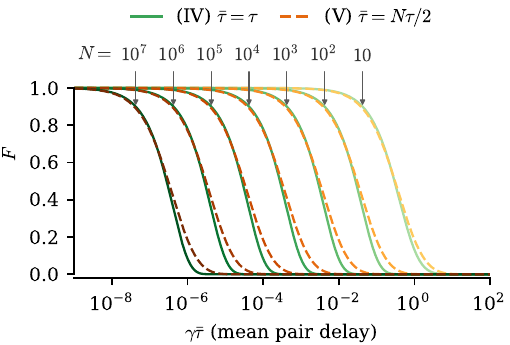}
    \caption{Trapping probability as a function of the mean pair delay for chains of $N=10$ to $10^{7}$ atoms at half filling, from Eq.~\eqref{eq:bound-IV} for the all-biclet state (solid) and from Eq.~\eqref{eq:fit-V} with $N\to c_\infty N$, $c_\infty=1.066$ (Appendix~\ref{app:IV-V}), for the nested pairs (dashed).}
    \label{fig:long-chains}
\end{figure}

Figure~\ref{fig:long-chains} extends the comparison to long chains. For $N\gg1$ and $\gamma\tau\ll1$, at fixed $N\gamma\tau$, Eq.~\eqref{eq:bound-IV} becomes
\begin{equation}
    F_{\rm IV}\simeq e^{-N\gamma\bar\tau/4},
    \label{eq:long-chain}
\end{equation}
so the trapping probability depends only on the product $N\gamma\bar\tau$. The exponent has a simple interpretation. Each pair of $\ket{\Pi_{\rm IV}}$ holds its excitation as a photon between its atoms with probability $P_{\rm ph}\simeq\gamma\tau/2$, so the trapped state contains on average $\bar n_{\rm ph}=M P_{\rm ph}\simeq N\gamma\bar\tau/4$ photons (Sec.~\ref{sec:sc-field}). The atomic initial state contains none and by Eq.~\eqref{eq:long-chain}, $F_{\rm IV}\simeq e^{-\bar n_{\rm ph}}$, the product of the overlaps of the $N/2$ pairs with their BICs.

At any fixed delay, the trapping probability vanishes for $N\to\infty$, whereas at $\gamma\tau=0$ it is equal to one for every $N$. A delay that is negligible for a few atoms is therefore not negligible for many atoms, and the Markovian description is valid only for small ensembles, $\gamma\bar\tau/4\ll1/N$. The number of excitations, rather than the number of atoms, determines this limit. 
At a fixed $M$, adding atoms in the ground state reduces $F$ only if they lengthen the pairs and only until each pair exceeds the screening length $1/\theta$ of Eq.~\eqref{eq:theta_g}. For instance, a single pair between the end atoms is trapped with probability $\cosh[(N/2-1)\theta]/\cosh(N\theta/2)\to e^{-\theta}$ for $N\to\infty$ (Appendix~\ref{app:IV-V}). 
If the delay is kept fixed, the trapping probability of an initial state formed by singlet pairs vanishes for $N\to\infty$ only when $M$ grows with $N$. This is consistent with the single-excitation result in Ref.~\cite{Mukhopadhyay2026}, where the onset of non-Markovian dynamics of superradiant states is set by $\chi=N\gamma\tau_\ell$, the end-to-end delay $\tau_\ell$ measured against the collective lifetime. For nested pairs $N\gamma\bar\tau\simeq\chi/2$, whereas for the all-biclet pairing $N\gamma\bar\tau\simeq\gamma\tau_\ell$.

The practical impact of this bound depends strongly on the experimental platform. For atoms trapped along an optical nanofiber under the Bragg condition, the spacing is $d=\lambda_g/2$, where $\lambda_g$ is the guided wavelength; thus, $\tau\simeq\lambda_0/2c\approx1.4$~fs for the Cs D$_2$ line. With an emission rate into the guided mode $\gamma=\beta\gamma_0$ and $\beta\sim10^{-2}$~\cite{Vetsch2010,Corzo2016}, we obtain $\gamma\tau\approx5\times10^{-10}$. The critical size is then $N_c\sim10^{10}$ for the all-biclet state and $N_c\sim10^{5}$ for nested pairs, far above the $\sim10^{3}$ atoms of current traps. For $N=10^3$ the delay reduces the trapping probability only by $1-F\simeq10^{-7}$ for the all-biclet state and $6\times10^{-5}$ for nested pairs; thus, the Markovian description of the dark states holds there. A spacing $d=\lambda_g$ doubles $\tau$ and does not change the conclusion. In these systems, trapping is limited by the emission into nonguided modes, which are not included here. In contrast, in superconducting circuits coupled to slow-light waveguides, $\gamma\tau\gtrsim1$ has been reached~\cite{Ferreira2021}. There, by Eq.~\eqref{eq:long-chain}, a half-filled chain is restricted to a few emitters, and the delay becomes the main constraint on preparing many trapped excitations from atomic states.

\begin{figure}
    \centering
    \includegraphics[width=0.9\linewidth]{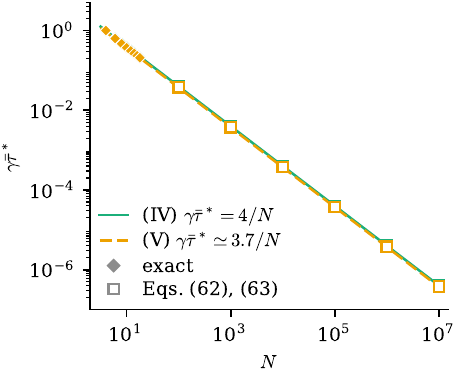}
    \caption{Crossover delay $\gamma\bar\tau^*$ as a function of $N$ for a half-filled chain. Lines show $\gamma\bar\tau^*=4/N$ (IV) and $\gamma\bar\tau^*\approx3.7/N$ (V). Filled symbols come from the exact projection ($4\le N\le18$), and open squares from Eqs.~\eqref{eq:bound-IV} and~\eqref{eq:fit-V} ($N=10^2\ldots10^7$), the latter with $c_\infty=1.066$. By inverting these relations we obtain the critical size $N_c\simeq4/\gamma\bar\tau$ for (IV) and $N_c\simeq3.7/\gamma\bar\tau$ for (V). }
    \label{fig:crossover}
\end{figure}

We define the crossover delay $\bar\tau^*$ as the delay at which $F$ decreases fastest with $\ln(\gamma\bar\tau)$, that is, the inflection point of $F$ on the logarithmic axis, which is also the delay that maximizes the trapped field, Eq.~\eqref{eq:trapped-field} (Sec.~\ref{sec:sc-field}). For the all-biclet state, $\gamma\bar\tau^*=4/N$, Eq.~\eqref{eq:optimum}, and for the nested pairs, we find $\gamma\bar\tau^*\approx3.7/N$. Both laws agree with the exact projection for $8\le N\le18$ and with Eqs.~\eqref{eq:bound-IV} and~\eqref{eq:fit-V} up to $N=10^7$ (Fig.~\ref{fig:crossover}). The product $N\gamma\bar\tau/4$ is, to the lowest order, the mean number of photons $\bar n_{\rm ph}$ stored in the waveguide by the bound state (Sec.~\ref{sec:sc-field}). It reaches one at the crossover, where the sensitivity of the trapping to the delay is maximal (Sec.~\ref{sec:sc-field}). There, $\bar n_{\rm ph}\simeq 1$ for the all-biclet state and $\bar n_{\rm ph}\approx0.6$ for nested pairs with $N=10$. Therefore, the Markovian description with purely atomic dark states holds while the trapped field carries much less than one photon.

Conversely, for a given delay there is a critical size
\begin{equation}
N_c\simeq\frac{4}{\gamma\bar\tau},
\label{eq:Nc}
\end{equation}
which sets the scale on which the trapping of all excitations is lost. This threshold concerns the error-free preparation of all $M$ excitations in $\mathcal D_M$ from an atomic state, and not the total trapped population. For the all-biclet state with $\gamma\tau\ll1$, above $N_c$ each biclet still traps its excitation with probability $(1+\gamma\tau/2)^{-1}\simeq1$. For an $M$-excitation register encoded in $\mathcal D_M$, however, the loss of a single photon is already a logical erasure error, so that $F$ and $N_c$ set the operational threshold for preparing the register. For the all-biclet state, by Eq.~\eqref{eq:long-chain}, $F_{\rm IV}\simeq e^{-N/N_c}$, so that at $N=N_c$ the trapping probability has dropped to $e^{-1}$ and the trapped state stores on average one photon, while each biclet stores its photon only with probability $2/N_c$. The loss is therefore the accumulation of $N/2$ independent pair losses of order $\gamma\tau/2$. The delay of each pair remains negligible, and it limits the preparation only through the number of pairs. For nested pairs, $\bar\tau=N\tau/2$ depends on $N$ and, with the prefactor $3.7$ instead of $4$, Eq.~\eqref{eq:Nc} becomes an implicit relation with solution $N_c\simeq\sqrt{7.4/\gamma\tau}$, at which $F_{\rm V} \simeq0.46$ ($0.48$ from Eq.~\eqref{eq:fit-V} and $0.44$ with $c_\infty$). A half-filled chain much larger than $N_c$ traps all its excitations only with exponentially small probability. Therefore, a register with many excitations is better distributed over several ensembles, each below the critical size, which favors modular architectures based on quantum interconnects~\cite{Monroe2014,Awschalom2021}.


\section{Conclusion and Outlook}
\label{sec:discussion}

We have established an exact analytical framework for the multi-excitation bound states in the continuum (BICs) of an $N$-atom chain coupled to a bidirectional waveguide under the Bragg condition, valid for arbitrary excitation number $M$ and arbitrary propagation delay $\gamma\tau$. By promoting two-atom BICs to composite BIC creation operators (BCOs), we derived their commutation algebra, a nearest-neighbor biclet decomposition, and a hard-core exclusion rule forbidding stationary BICs from sharing an atom. Combining this algebraic structure with three exact properties---the vectorial dark condition $\hat J\ket{\Psi}=0$, atomic uniqueness of every BIC, and completeness of noncrossing pairings---we proved that the Rumer valence-bond states form a basis of the full $M$-excitation dark subspace $\mathcal D_M$.

Three main physical conclusions can be drawn from this framework. First, the retardation does not alter the dimension or atomic structure of the dark subspace. For any delay, $\mathcal D_M$ is isomorphic to the Markovian dark subspace $\ker\hat J\cap\mathcal A_M$, preserving the half-filling bound $M\le N/2$. Instead, the propagation delay acts purely as a photonic dressing that deforms the dark subspace metric through the Gram matrix $G^{(M)}$, breaks the permutation symmetry, and weights each pairing according to its spatial extent. In the single-excitation sector, the inverse metric is the lattice Green's function of a screened Poisson equation with screening length $(\gamma\tau)^{-1/2}$ (in units of the interatomic spacing), which recovers the scaling of the delay-induced correlation localization~\cite{Vera2026}.

Second, the resulting orthogonal projector $\hat P_{\mathcal D_M}$ yields both the asymptotic probability $F$ of trapping all $M$ excitations from an arbitrary initial state and the optimal atomic state for preparing a desired atom--photon BIC. Because the preparation efficiency is upper-bounded by the target's atomic weight, states with large photonic components, such as long-range or nested pairings, are costly to prepare from purely atomic states. Consequently, nearest-neighbor singlet configurations, which minimize the mean pair delay $\bar\tau$, are the most robust against both retardation and increasing ensemble size.

Third, we established an exact identity equating the mean trapped photon number $\bar n_{\rm ph}$ to minus the logarithmic slope of the trapping probability, $\bar n_{\rm ph}=-\partial\ln F/\partial\ln(\gamma\bar\tau)$, making the trade-off between stored light and trapping probability quantitative. At half filling, both all-biclet and nested pairings follow nearly the same curve up to the crossover as a function of $\gamma\bar\tau$, with a pairing-independent first-order loss $1-F\simeq N\gamma\bar\tau/4$. The effective trapped photon number $F\bar n_{\rm ph}$ peaks at the crossover scale $N_c\simeq4/(\gamma\bar\tau)$, where the dark state stores on average of the order of one waveguide photon collectively, even though each pair holds a photon with probability $\sim1/N$. For $N\gg N_c$, full trapping from atomic states is exponentially suppressed. While current optical-nanofiber experiments lie well inside the Markovian regime ($N\ll N_c$) and are instead limited by nonguided emission, superconducting circuits coupled to slow-light waveguides, where delays longer than the emitter lifetime have been reached~\cite{Ferreira2021}, reach $N_c$ with only a few emitters, favoring modular quantum-memory architectures linked by photonic interconnects~\cite{Monroe2014,Awschalom2021}.

This study provides an analytical bridge between Markovian multi-excitation dark-state constructions~\cite{Paulisch2016,Holzinger2022,RubiesBigorda2026}, single-excitation delayed wQED~\cite{Dinc2019,Vera2026,Mukhopadhyay2026}, and numerical many-body studies~\cite{ArranzRegidor2025,Capurso2026}. Our analysis assumes two-level emitters at the Bragg condition, a linear dispersion and equal coupling to both propagation directions, and neglects nonguided loss; extending the framework to multilevel emitters, where the hard-core exclusion rule may be modified, will be an important step toward developing delayed quantum memory and routing protocols. Finally, because $\hat P_{\mathcal D_M}$ projects only within the fixed-$M$ sector, determining how delayed dynamics populate lower dark subspaces $\mathcal D_{q<M}$ and whether the peak of $F\bar n_{\rm ph}$ signals a dynamical maximum of non-Markovian memory or atom--field correlations is a natural direction for future work. More broadly, framing the delayed multi-excitation dark subspace as spanned by photon-dressed valence bonds provides a general analytical blueprint for non-Markovian many-body quantum-optical systems. Beyond establishing practical scaling bounds for preparing waveguide-based quantum memories from atomic states, this operator approach opens avenues for engineering tailored atom--photon entangled states, optimizing dissipative state-preparation protocols, and guiding the architecture of modular photonic quantum networks, where finite propagation times are an intrinsic feature rather than a negligible perturbation.

\begin{acknowledgments}
P.S. and F.Q. acknowledge support from the National Agency for Research and Development (ANID) through Project FONDECYT Grants No. 1240204 and ANID-Subdirecci\'on de Capital Humano/Doctorado Nacional/2024-21242548, respectively. P.B.-B. acknowledges support from the PAPIIT-DGAPA Grant No. IG101324. 
\end{acknowledgments}

\bibliography{ref_AA}

\appendix

\clearpage

\section{Pole structure and stationary state}
\label{app:poles}

\paragraph*{Delay differential equation.}
Formally integrating Eq.~\eqref{eq:eom-b} with $b_{\alpha,\eta}(0)=0$,
\begin{align}
    b_{\alpha,\eta}(t)={}&-ig_0\sum_{m=i,j}e^{-ik_{\alpha\eta}z_m}
    \notag\\
    &\times\int_0^t dT\,e^{-i\Delta_\alpha(t-T)}a^{(m)}(T),
    \label{eq:A-bformal}
\end{align}
and substituting into Eq.~\eqref{eq:eom-a}, with $g_\alpha\approx g_0$,
\begin{align}
    \dot a^{(r)}(t)={}&-2\pi|g_0|^2\sum_{\eta=\pm1}\sum_{m=i,j} e^{i\eta\omega_0\frac{z_r-z_m}{v}}
    \notag\\
    &\times\int_0^t dT\,a^{(m)}(T) \delta\Big(t-T-\eta\,\frac{z_r-z_m}{v}\Big).
    \label{eq:A-delta}
\end{align}
For $m=r$, the delta lies at the boundary $T=t$ and contributes with weight $1/2$ for each $\eta$. For $m\neq r$, it lies inside $[0,t]$ only for $\eta(z_r-z_m)>0$ and $t\ge\tau_{ij}$. With $\gamma=4\pi|g_0|^2$ this is Eq.~\eqref{eq:DDE}.

\paragraph*{Poles.}
For the initial condition $a^{(i)}(0)=-e^{i\phi_{ij}}a^{(j)}(0)=1/\sqrt2$ and $e^{2i\phi_{ij}}=1$, from the Laplace transform of Eq.~\eqref{eq:DDE}, $\tilde a^{(i)}(s)=-e^{i\phi_{ij}}\tilde a^{(j)}(s)=1/[\sqrt2\,D(s)]$, which is Eq.~\eqref{eq:laplace}, with
\begin{equation}
    D(s)=s+\frac{\gamma}{2}-\frac{\gamma}{2}e^{-\tau_{ij}s}.
\end{equation}
The condition $D(s)=0$ reads
\begin{align}
    &\tau_{ij}\Big(s+\frac{\gamma}{2}\Big)\,e^{\tau_{ij}(s+\gamma/2)}=\frac{\gamma\tau_{ij}}{2}\,e^{\gamma\tau_{ij}/2}
    \notag\\
    &\Longrightarrow\ 
    s_\nu=\frac{1}{\tau_{ij}}\Big[W_\nu\Big(\frac{\gamma\tau_{ij}}{2}\,e^{\gamma\tau_{ij}/2}\Big)-\frac{\gamma\tau_{ij}}{2}\Big],
    \label{eq:A-poles}
\end{align}
where $W_\nu$, with $\nu\in\mathbb Z$, is the $\nu$th branch of the Lambert $W$ function. Since $\gamma\tau_{ij}>0$, $W_0\big(\tfrac{\gamma\tau_{ij}}{2}e^{\gamma\tau_{ij}/2}\big)=\gamma\tau_{ij}/2$ and $s_0=0$. No other pole lies in $\mathrm{Re}\,s\ge0$, since there
\begin{equation}
    \Big|s+\frac{\gamma}{2}\Big|\ge\frac{\gamma}{2}\ge \Big|\frac{\gamma}{2}e^{-\tau_{ij}s}\Big|,
\end{equation}
with equality only at $s=0$. Hence $\mathrm{Re}\,s_\nu<0$ for $\nu\neq0$. Using $\frac{\gamma}{2}e^{-\tau_{ij}s_\nu}=s_\nu+\frac{\gamma}{2}$, the residues are $1/D'(s_\nu)$, with
\begin{equation}
    D'(s_\nu)=1+\tau_{ij}\Big(s_\nu+\frac{\gamma}{2}\Big)=1+W_\nu\Big(\frac{\gamma\tau_{ij}}{2}\,e^{\gamma\tau_{ij}/2}\Big),
    \label{eq:A-residue}
\end{equation}
and
\begin{equation}
    a^{(i)}(t)=-e^{i\phi_{ij}}a^{(j)}(t) = \frac{1}{\sqrt2}\sum_{\nu\in\mathbb Z}\frac{e^{s_\nu t}}{D'(s_\nu)}.
    \label{eq:A-alambert}
\end{equation}
All terms with $\nu\neq0$ decay, and only the term with $\nu=0$ remains, with $D'(0)=1+\gamma\tau_{ij}/2$,
\begin{equation}
    \lim_{t\to\infty}a^{(i)}(t)=\frac{1}{\sqrt2}\,\frac{1}{1+\frac{\gamma\tau_{ij}}{2}},
\end{equation}
in agreement with the final-value theorem, Eq.~\eqref{eq:fvt}. The pole $s_0=0$ is simple, since $D'(0)\neq0$.

\paragraph*{Photonic amplitude.}
Inserting Eq.~\eqref{eq:A-alambert} in Eq.~\eqref{eq:A-bformal} and integrating we obtain 
\begin{equation}
    b_{\alpha,\eta}(t)=\frac{K_{\alpha,\eta}}{\sqrt2}\sum_{\nu\in\mathbb Z} \frac{e^{s_\nu t}-e^{-i\Delta_\alpha t}}{(i\Delta_\alpha+s_\nu)\,D'(s_\nu)},
\end{equation}
with
\begin{equation}
    K_{\alpha,\eta}\equiv-2\eta g_0\,e^{-i\eta\phi_{ij}/2}\, e^{-ik_{\alpha\eta}z_c}\sin\Big(\frac{\Delta_\alpha\tau_{ij}}{2}\Big),
\end{equation}
and $z_c=(z_i+z_j)/2$ the center of the pair. For $t\to\infty$, $e^{s_\nu t}\to0$ for $\nu\neq0$, and
\begin{equation}
    b_{\alpha,\eta}(t)\;\longrightarrow\;b^{\rm B}_{\alpha,\eta} +b^{\rm out}_{\alpha,\eta}\,e^{-i\Delta_\alpha t},
    \label{eq:A-split}
\end{equation}
where
\begin{align}
    b^{\rm B}_{\alpha,\eta}&=\frac{K_{\alpha,\eta}}{\sqrt2\,\big(1+\frac{\gamma\tau_{ij}}{2}\big)}\,
    \frac{1}{i\Delta_\alpha},
    \label{eq:A-bB}\\
    b^{\rm out}_{\alpha,\eta}&=-\frac{K_{\alpha,\eta}}{\sqrt2}\sum_{\nu\in\mathbb Z}
    \frac{1}{(i\Delta_\alpha+s_\nu)\,D'(s_\nu)}.
    \label{eq:A-bout}
\end{align}
With $\sqrt2\,g_0=\sqrt{\gamma/2\pi}$, Eq.~\eqref{eq:A-bB} is Eq.~\eqref{eq:b-unnorm}. Both amplitudes are regular at $\Delta_\alpha=0$, since $K_{\alpha,\eta}\propto\sin(\Delta_\alpha\tau_{ij}/2)$ and $\mathrm{Re}\,s_\nu<0$ for $\nu\neq0$.

\paragraph*{Escaping radiation.}
The term $b^{\rm out}_{\alpha,\eta}e^{-i\Delta_\alpha t}$ evolves with the free-photon phase; thus, it is the amplitude of photons that propagate freely away from the atoms. Its $\nu=0$ term is equal to $-b^{\rm B}_{\alpha,\eta}$. It is the trapped photon profile with an opposite sign, released at $t=0$, while $b_{\alpha,\eta}(0)=0$ holds term by term in the sum over $\nu$. Being confined to $[z_j,z_i]$, it leaves the interatomic region within $0\le t\le\tau_{ij}$. The terms with $\nu\neq0$ are the radiation emitted by the decaying poles. The escaping and bound components become orthogonal,
\begin{equation}
    \sum_\eta\int d\Delta_\alpha\,\big(b^{\rm out}_{\alpha,\eta}\big)^* b^{\rm B}_{\alpha,\eta}\,e^{i\Delta_\alpha t} \xrightarrow{t\to\infty} 0.
\end{equation}

\paragraph*{Normalization.}
Normalizing the stationary component, the amplitudes of Eq.~\eqref{eq:BIC} are
\begin{align}
    a^{(i)}_{\rm BIC}&=-e^{i\phi_{ij}}a^{(j)}_{\rm BIC}=\frac{1}{\sqrt{2+\gamma\tau_{ij}}},
    \\
    b^{\rm BIC}_{\alpha,\eta}&=\frac{i\eta\,e^{-i\eta\phi_{ij}/2}}{\sqrt{2+\gamma\tau_{ij}}}
    \sqrt{\frac{\gamma}{\pi}}\,
    \frac{e^{-ik_{\alpha\eta}z_c}}{\Delta_\alpha}
    \sin\Big(\frac{\Delta_\alpha\tau_{ij}}{2}\Big),
\end{align}
with probability densities
\begin{equation}
    |a^{(r)}_{\rm BIC}|^2=\frac{1}{2+\gamma\tau_{ij}},\qquad
    |b^{\rm BIC}_{\alpha,\eta}|^2=\frac{\gamma}{\pi}\,
    \frac{\sin^2(\Delta_\alpha\tau_{ij}/2)}{(2+\gamma\tau_{ij})\,\Delta_\alpha^2}.
\end{equation}
Using $\int d\Delta_\alpha\,\sin^2(\Delta_\alpha\tau_{ij}/2)/\Delta_\alpha^2 =\pi\tau_{ij}/2$, the atomic and photonic probabilities are $2/(2+\gamma\tau_{ij})$ and $\gamma\tau_{ij}/(2+\gamma\tau_{ij})=P_{\rm ph}$, respectively, which add up to one. These amplitudes solve Eqs.~\eqref{eq:eom-a}--\eqref{eq:eom-b} exactly.


\section{Algebra of BIC operators and exclusion rule}
\label{app:B}

\subsection{Commutator}
\label{app:algebra}

As in Sec.~\ref{sec:algebra}, we split the BCO~\eqref{eq:BCO} into its atomic part, with coefficients $u^{(ij)}_r=\delta_{ri}-e^{i\phi_{ij}}\delta_{rj}$, and its photonic part, $\hat B^\dagger_{ij}=\hat A^\dagger_{ij}+\hat F^\dagger_{ij}$, with
\begin{align}
    \hat A^\dagger_{ij}&=\sum_{r=1}^{N}u^{(ij)}_r\hat\sigma^{(r)}_+,\\
    \hat F^\dagger_{ij}&=\sum_{\eta=\pm1}\int dx\,\psi^{(ij)}_\eta(x)\, \hat a^\dagger_\eta(x),\\
    \psi^{(ij)}_\eta(x)&=i\eta\sqrt{\frac{\gamma}{2v}}\, e^{i\eta k_0(x-z_i)}\,\mathbf 1_{[z_j,z_i]}(x).
    \label{eq:B-psi}
\end{align}
We use
\begin{align}
    [\hat\sigma^{(r)}_-,\hat\sigma^{(r')}_+]&=\delta_{rr'}(1-2\hat n_r),
    \label{eq:B-R1}\\
    [\hat a_\eta(x),\hat a^\dagger_{\eta'}(y)]&=\delta_{\eta\eta'}\delta(x-y),
    \label{eq:B-R2}
\end{align}
together with $[\hat\sigma^{(r)}_+,\hat\sigma^{(r')}_+]=0$, $[\hat a^\dagger_\eta(x),\hat a^\dagger_{\eta'}(y)]=0$, and the fact that atomic and field operators commute. By bilinearity, the cross terms vanish and
\begin{equation}
    [\hat B_{ij},\hat B^\dagger_{kl}]=[\hat A_{ij},\hat A^\dagger_{kl}] +[\hat F_{ij},\hat F^\dagger_{kl}] .
\end{equation}

\paragraph*{Atomic part.} From Eq.~\eqref{eq:B-R1},
\begin{equation}
    [\hat A_{ij},\hat A^\dagger_{kl}]  =\sum_{r}\big(u^{(ij)}_r\big)^*u^{(kl)}_{r}\,(1-2\hat n_r),
\end{equation}
where
$
\sum_r\big(u^{(ij)}_r\big)^*u^{(kl)}_r =\delta_{ik}-e^{i\phi_{kl}}\delta_{il}-e^{-i\phi_{ij}}\delta_{jk} +e^{i(\phi_{kl}-\phi_{ij})}\delta_{jl}
$
is nonzero only if the two pairs share an atom.

\paragraph*{Photonic part.} From Eq.~\eqref{eq:B-R2},
\begin{equation}
    [\hat F_{ij},\hat F^\dagger_{kl}] =\gamma\,\tau_{ij\cap kl}\cos\phi_{ik},
\end{equation}
where $\tau_{ij\cap kl}$ is the time of flight across the overlap of the segments $[z_j,z_i]$ and $[z_l,z_k]$. The sum of both parts is Eqs.~\eqref{eq:commutator}--\eqref{eq:Lambda}. From the same relations, $[\hat B^\dagger_{ij},\hat B^\dagger_{kl}]=0$.

\subsection{Exclusion rule}
\label{app:exclusion}

We give the details of the proof of Theorem~1. Let $b^{(ij)}_{\alpha,\eta}$ be the photonic amplitude of $\hat B^\dagger_{ij}$ in Eq.~\eqref{eq:BIC}, so that $\hat B^\dagger_{ij}=\sum_r u^{(ij)}_r\hat\sigma^{(r)}_+ +\hat F^\dagger_{ij}$ with $\hat F^\dagger_{ij}=\sum_\eta\int  d\Delta_\alpha\,b^{(ij)}_{\alpha,\eta}\,\hat a^\dagger_{\alpha,\eta}$. Since $\hat B^\dagger_{ij}| G^{(N)},\{0\}\rangle $ is an eigenstate with zero eigenvalue, from Eqs.~\eqref{eq:eom-a}--\eqref{eq:eom-b} extended to $N$ atoms, with $a^{(r)}=u^{(ij)}_r$,
\begin{align}
    \Delta_\alpha\,b^{(ij)}_{\alpha,\eta}&=-g_0 \sum^N_{s=1} e^{-ik_{\alpha\eta}z_s}u^{(ij)}_s,
    \label{eq:B-emission}\\
    0&=\sum_\eta\int d\Delta_\alpha\,g_0\, e^{ik_{\alpha\eta}z_r}\,b^{(ij)}_{\alpha,\eta}\qquad\forall r .
    \label{eq:B-node}
\end{align}
For $r=i,j$, Eq.~\eqref{eq:B-node} is Eq.~\eqref{eq:eom-a} with $\dot a^{(r)}=0$. For the remaining atoms of the uniform chain it follows from the real-space field of the BIC, Eq.~\eqref{eq:Aij}, which is proportional to $\sin[k_0(x-z_i)]$ and vanishes at every $z_r$, since every atom lies at a node of its field.

We now derive Eq.~\eqref{eq:H-B}. From Eqs.~\eqref{eq:Hint} and~\eqref{eq:H}, 
\begin{align}
    [\hat H,\hat\sigma^{(s)}_+]&=\hbar g_0\,(1-2\hat n_s)\sum_\eta\int d\Delta_\alpha\,e^{-ik_{\alpha\eta}z_s}\,\hat a^\dagger_{\alpha,\eta},
    \\
    [\hat H,\hat a^\dagger_{\alpha,\eta}]&=\hbar\Delta_\alpha\,\hat a^\dagger_{\alpha,\eta}+\hbar g_0\sum_{r}e^{ik_{\alpha\eta}z_r}\,\hat\sigma^{(r)}_+ .
\end{align}
Hence
\begin{align}
    [\hat H,\hat B^\dagger_{ij}]={}&\hbar\sum_\eta\int  d\Delta_\alpha\Big[g_0\sum_s e^{-ik_{\alpha\eta}z_s}u^{(ij)}_s(1-2\hat n_s)
    \notag\\
    &+\Delta_\alpha b^{(ij)}_{\alpha,\eta}\Big]\hat a^\dagger_{\alpha,\eta}
    \notag\\
    &+\hbar\sum_r\hat\sigma^{(r)}_+\sum_\eta\int  d\Delta_\alpha\,g_0\,e^{ik_{\alpha\eta}z_r}\,b^{(ij)}_{\alpha,\eta}.
\end{align}
The last line vanishes by Eq.~\eqref{eq:B-node}, and by Eq.~\eqref{eq:B-emission} the terms in the square bracket without $\hat n_s$ cancel. Only the hard-core term remains and, with $g_0=\sqrt{\gamma/4\pi}$, this is Eq.~\eqref{eq:H-B}. Projecting $[\hat H,\hat B^\dagger_{kl}]\hat B^\dagger_{ij}| G^{(N)},\{0\}\rangle $ onto $\hat\sigma^{(r)}_+\hat a^\dagger_{\alpha,\eta}| G^{(N)},\{0\}\rangle $, with $\langle\{0\}|\hat a_{\alpha,\eta}\hat c^\dagger_r|\{0\}\rangle=e^{-ik_{\alpha\eta}z_r}$, we obtain Eq.~\eqref{eq:residual}. For $M$ BCOs, $\hat H\prod_s\hat B^\dagger_{\kappa_s}| G^{(N)},\{0\}\rangle =\sum_s\big(\prod_{t<s}\hat B^\dagger_{\kappa_t}\big)[\hat H,\hat B^\dagger_{\kappa_s}]\big(\prod_{t>s}\hat B^\dagger_{\kappa_t}\big)| G^{(N)},\{0\}\rangle $. Moving each $\hat n_r$ of Eq.~\eqref{eq:H-B} to the right with $[\hat n_r,\hat B^\dagger_{\kappa}]=u^{(\kappa)}_r\hat\sigma^{(r)}_+$ and $\hat n_r| G^{(N)},\{0\}\rangle =0$, only terms proportional to $u^{(\kappa_s)}_r u^{(\kappa_{s'})}_r$ with $s\neq s'$ remain, which vanish for disjoint pairs. This is part (ii) of Theorem~1.


\section{Proofs of Theorems 2 and 3}
\label{app:darkM}

In this appendix we give the details of the proofs of Theorems~2 and~3 and of the bound Eq.~\eqref{eq:dim-bound}, that is, for every $\gamma\tau$
\begin{equation}
    \dim\mathcal D_M\le\dim\big(\ker\hat J\cap\mathcal A_M\big),
    \label{eq:C-theorem}
\end{equation}
where $\mathcal A_M$ is the space of atomic states with $M$ excitations and no photons,
\begin{equation}
    \mathcal A_M\equiv{\rm span}\big\{\hat\sigma^K_+| G^{(N)},\{0\}\rangle :\ |K|=M\big\},
\end{equation}
with $\hat\sigma^K_\pm\equiv\prod_{k\in K}\hat\sigma^{(k)}_\pm$ and $K$ running over the subsets of $M$ atoms.

The proof comprises three steps. (i) A BIC contains no photons outside the chain and satisfies Eqs.~\eqref{eq:BIC-props}, so that its atomic part lies in $\ker\hat J$ (Theorem~2). (ii) A BIC whose atomic part vanishes is the zero vector, and every BIC has a zero eigenvalue. Hence, $\mathcal D_M$ is a linear space, and the map $\mathcal P$, which assigns to each BIC its atomic part, is linear and injective (Theorem~3). (iii) An injective linear map from $\mathcal D_M$ into $\ker\hat J\cap\mathcal A_M$ implies Eq.~\eqref{eq:C-theorem}. First, we derive the exact equations used in step (i).

As in Sec.~\ref{sec:model}, a BIC is a normalizable eigenstate of Eq.~\eqref{eq:H}. Throughout, $\ket\Psi\in\mathcal H_M$ is such a state,
\begin{equation}
    \hat H\ket\Psi=E\ket\Psi,\qquad \langle\Psi|\Psi\rangle<\infty ,
\end{equation}
with $E$ not fixed a priori. Its atomic amplitudes are
\begin{equation}
    a_K\equiv\langle G^{(N)},\{0\}|\hat\sigma^K_-\ket\Psi,\qquad |K|=M,
    \label{eq:C-aK}
\end{equation}
and its atomic part is $\sum_Ka_K\hat\sigma^K_+| G^{(N)},\{0\}\rangle \in\mathcal A_M$. For $M=1$ they are the amplitudes $a^{(r)}$ of Sec.~\ref{sec:darkcondition}. The field operators $\hat a_\eta(x)$ of Sec.~\ref{sec:bco} satisfy $[\hat a_\eta(x),\hat a^\dagger_{\eta'}(y)]=\delta_{\eta\eta'}\delta(x-y)$, and Eqs.~\eqref{eq:Hint} and~\eqref{eq:H} read $\hat H=\hat H_F+\hat H_{\rm int}$, with
\begin{align}
    \hat H_F={}&\hbar\sum_{\eta}\int dx\,\hat a^\dagger_\eta(x)\,
    (-i\eta v\,\partial_x-\omega_0)\,\hat a_\eta(x),
    \label{eq:C-H}\\
    \hat H_{\rm int}={}&\hbar\sqrt{\frac{\gamma v}{2}}\sum_{r,\eta}
    \big[\hat\sigma^{(r)}_+\hat a_\eta(z_r)+\mathrm{H.c.}\big].
    \notag
\end{align}
Since each component $\hat a_\eta(x)\ket\Psi$ jumps at the atoms [Eq.~\eqref{eq:C-jump} below], a field operator evaluated at an atom is understood as the average of its lateral limits at $z_r^+$ and $z_r^-$.

Finally, we use the states of $\mathcal H_{M-1}$
\begin{equation}
    \hat\sigma^{(r)}_-\ket\Psi,\qquad \hat a_\eta(x)\ket\Psi,
    \label{eq:C-defs}
\end{equation}
obtained from $\ket\Psi$ by removing an atomic excitation at atom $r$ or a photon at $x$, together with the unitary operator $\hat W(t)\equiv e^{-i(\hat H-E)t/\hbar}$, which satisfies $\hat W(t)\hat W(t')=\hat W(t+t')$.


\paragraph*{Field between atoms.}
The field component $\hat a_\eta(x)\ket\Psi$ satisfies
\begin{align}
    i\hbar\eta v\,\partial_x\hat a_\eta(x)\ket\Psi={}&(\hat H-E-\hbar\omega_0)\,\hat a_\eta(x)\ket\Psi
    \notag\\
    &+\hbar\sqrt{\frac{\gamma v}{2}}\sum_{r}\delta(x-z_r)\,\hat\sigma^{(r)}_-\ket\Psi .
    \label{eq:C-fieldeq}
\end{align}
Consequently, for $x,x'$ in the same interval between neighboring atoms,
\begin{equation}
    \hat a_\eta(x)\ket\Psi=e^{i\eta k_0(x-x')}\,\hat W\Big(\eta\,\frac{x-x'}{v}\Big)\hat a_\eta(x')\ket\Psi,
    \label{eq:C-prop}
\end{equation}
and at each atom
\begin{equation}
    \big[\hat a_\eta(z_r^+)-\hat a_\eta(z_r^-)\big]\ket\Psi=-i\eta\sqrt{\frac{\gamma}{2v}}\,\hat\sigma^{(r)}_-\ket\Psi .
    \label{eq:C-jump}
\end{equation}
To show this, from Eq.~\eqref{eq:C-H},
\begin{align}
    [\hat a_\eta(x),\hat H_F]&=\hbar\,(-i\eta v\,\partial_x-\omega_0)\,\hat a_\eta(x),
    \\
    [\hat a_\eta(x),\hat H_{\rm int}]&=\hbar\sqrt{\frac{\gamma v}{2}}
    \sum_r\delta(x-z_r)\,\hat\sigma^{(r)}_- .
\end{align}
Applying $\hat a_\eta(x)$ to $(\hat H-E)\ket\Psi=0$ and moving it to the right,
\begin{align}
    0={}&(\hat H-E)\,\hat a_\eta(x)\ket\Psi+\hbar\,(-i\eta v\,\partial_x-\omega_0)\,\hat a_\eta(x)\ket\Psi
    \notag\\
    &+\hbar\sqrt{\frac{\gamma v}{2}}\sum_r\delta(x-z_r)\,\hat\sigma^{(r)}_-\ket\Psi ,
\end{align}
which is Eq.~\eqref{eq:C-fieldeq}. Between atoms the delta terms vanish and $\partial_x\hat a_\eta(x)\ket\Psi=-(i\eta/\hbar v)(\hat H-E-\hbar\omega_0)\,\hat a_\eta(x)\ket\Psi$, whose solution is Eq.~\eqref{eq:C-prop}. Integrating Eq.~\eqref{eq:C-fieldeq} over $(z_r-\epsilon,z_r+\epsilon)$ and taking $\epsilon\to0$, only the derivative and the delta at $z_r$ contribute, $i\hbar\eta v\,[\hat a_\eta(z_r^+)-\hat a_\eta(z_r^-)]\ket\Psi =\hbar\sqrt{\gamma v/2}\,\hat\sigma^{(r)}_-\ket\Psi$, which is Eq.~\eqref{eq:C-jump}.

By Eq.~\eqref{eq:C-jump}, the jumps of the two directions $\eta=\pm1$ are opposite. Hence the sum $\sum_\eta\hat a_\eta(x)\ket\Psi$ is continuous at every atom, and by Eq.~\eqref{eq:E-real} it is proportional to the field of Eq.~\eqref{eq:nodes},
\begin{equation}
    \hat{\mathbf E}^{(+)}(x)\ket\Psi=\sqrt{2\pi v}\,\mathcal E_0\hat{\mathbf e}_0\sum_{\eta=\pm1}\hat a_\eta(x)\ket\Psi .
    \label{eq:C-Efield}
\end{equation}


\paragraph*{No photon outside the chain.}
We now show that $\hat a_\eta(x)\ket\Psi=0$ for $x<z_1$ and for $x>z_N$, which is the first statement of Theorem~2. For $x<z_1$, by Eq.~\eqref{eq:C-prop} with $x'=z_1^-$ and the unitarity of $\hat W$, $\lVert\hat a_\eta(x)\ket\Psi\rVert=\lVert\hat a_\eta(z_1^-)\ket\Psi\rVert$, a constant. On the other hand, since a state with $M$ excitations contains at most $M$ photons,
\begin{equation}
    \sum_\eta\int_{-\infty}^{z_1}dx\,\lVert\hat a_\eta(x)\ket\Psi\rVert^2
    \le\langle\Psi|\hat N_{\rm ph}|\Psi\rangle\le M\langle\Psi|\Psi\rangle<\infty ,
\end{equation}
with $\hat N_{\rm ph}=\sum_\eta\int dx\,\hat a^\dagger_\eta(x)\hat a_\eta(x)$ the photon number of Sec.~\ref{sec:sc-field} in real space. The integral of a constant over an infinite half-line is finite only if the constant vanishes, hence $\hat a_\eta(z_1^-)\ket\Psi=0$ and $\hat a_\eta(x)\ket\Psi=0$ for all $x<z_1$. The same argument applies to $x>z_N$. A nonzero amplitude outside the chain would correspond to a photon that moves away with constant amplitude, which is not normalizable.


\paragraph*{Field at the atoms.}
The field at atom $r$ is
\begin{equation}
    \sum_\eta\hat a_\eta(z_r)\ket\Psi=-i\sqrt{\frac{\gamma}{2v}} \sum_{s=1}^{N}e^{i\phi_{rs}}\,\hat W(\tau_{rs})\,\hat\sigma^{(s)}_-\ket\Psi ,
    \label{eq:C-field}
\end{equation}
and, since no photon lies to the left of the chain,
\begin{equation}
    \sum_{s=1}^{N}e^{i\phi_{s1}}\,\hat W(\tau_{s1})\,\hat\sigma^{(s)}_-\ket\Psi=0 .
    \label{eq:C-noout}
\end{equation}

We first construct the right-moving component, $\eta=+1$, from left to right. It starts from $\hat a_+(z_1^-)\ket\Psi=0$, since no photon lies outside the chain. At atom $1$, by Eq.~\eqref{eq:C-jump},
\begin{equation}
    \hat a_+(z_1^+)\ket\Psi=-i\sqrt{\frac{\gamma}{2v}}\,\hat\sigma^{(1)}_-\ket\Psi .
\end{equation}
Between atoms $1$ and $2$ there is no source and, by Eq.~\eqref{eq:C-prop} with $x=z_2^-$ and $x'=z_1^+$, this amplitude evolves over the time of flight $\tau_{21}$,
\begin{equation}
    \hat a_+(z_2^-)\ket\Psi=-i\sqrt{\frac{\gamma}{2v}}\,
    e^{ik_0(z_2-z_1)}\,\hat W(\tau_{21})\,\hat\sigma^{(1)}_-\ket\Psi .
\end{equation}
At atom $2$, by Eq.~\eqref{eq:C-jump}, the emission of that atom is added, $\hat a_+(z_2^+)\ket\Psi=\hat a_+(z_2^-)\ket\Psi-i\sqrt{\gamma/2v}\,\hat\sigma^{(2)}_-\ket\Psi$, and in the propagation to $z_3^-$ both terms are multiplied by $e^{ik_0(z_3-z_2)}\hat W(\tau_{32})$. Since the phases add and so do the times of flight, $\hat W(\tau_{32})\hat W(\tau_{21})=\hat W(\tau_{31})$,
\begin{align}
    \hat a_+(z_3^-)\ket\Psi=-i\sqrt{\frac{\gamma}{2v}}\Big[{} & e^{ik_0(z_3-z_1)}\hat W(\tau_{31})\,\hat\sigma^{(1)}_-\ket\Psi
    \notag\\
    &+e^{ik_0(z_3-z_2)}\hat W(\tau_{32})\,\hat\sigma^{(2)}_-\ket\Psi\Big].
\end{align}
Each atom to the left of $z_3$ contributes its emission, with the phase and the evolution accumulated during its own time of flight. Continuing in this way,
\begin{equation}
    \hat a_+(z_r^-)\ket\Psi=-i\sqrt{\frac{\gamma}{2v}}\sum_{s<r}
    e^{ik_0(z_r-z_s)}\,\hat W(\tau_{rs})\,\hat\sigma^{(s)}_-\ket\Psi .
    \label{eq:C-phiplus}
\end{equation}

The left-moving component, $\eta=-1$, is constructed in the same way, from right to left. Repeating the argument with the atoms to the right of $r$,
\begin{equation}
    \hat a_-(z_r^+)\ket\Psi=-i\sqrt{\frac{\gamma}{2v}}\sum_{s>r}
    e^{ik_0(z_s-z_r)}\,\hat W(\tau_{rs})\,\hat\sigma^{(s)}_-\ket\Psi .
    \label{eq:C-phiminus}
\end{equation}
In both cases the field arriving at atom $r$ is the sum of the emissions of the atoms on the side it comes from, each with the evolution $\hat W(\tau_{rs})$ accumulated along the way.

Since $\sum_\eta\hat a_\eta(x)\ket\Psi$ is continuous at $z_r$, we evaluate it as the limit from the left. By Eq.~\eqref{eq:C-jump} with $\eta=-1$, $\hat a_-(z_r^-)\ket\Psi=\hat a_-(z_r^+)\ket\Psi-i\sqrt{\gamma/2v}\,\hat\sigma^{(r)}_-\ket\Psi$, so that
\begin{align}
    \sum_\eta\hat a_\eta(z_r)\ket\Psi={}&\hat a_+(z_r^-)\ket\Psi+\hat a_-(z_r^+)\ket\Psi
    \notag\\
    &-i\sqrt{\frac{\gamma}{2v}}\,\hat\sigma^{(r)}_-\ket\Psi .
\end{align}
With Eqs.~\eqref{eq:C-phiplus} and~\eqref{eq:C-phiminus} and $e^{ik_0|z_r-z_s|}=e^{i\phi_{rs}}$, this is Eq.~\eqref{eq:C-field}. With the average of the lateral limits of each component the result is the same. Finally, since no photon lies to the left of the chain,
\begin{equation}
    0=\hat a_-(z_1^-)\ket\Psi=-i\sqrt{\frac{\gamma}{2v}}\sum_{s=1}^{N} e^{ik_0(z_s-z_1)}\,\hat W(\tau_{s1})\,\hat\sigma^{(s)}_-\ket\Psi ,
\end{equation}
which is Eq.~\eqref{eq:C-noout}.


\paragraph*{Atomic equation.}
The states $\hat\sigma^{(r)}_-\ket\Psi$ satisfy
\begin{align}
    (\hat H-E)\,\hat\sigma^{(r)}_-\ket\Psi={}&i\hbar\frac{\gamma}{2}\,(1-2\hat n_r)
    \notag\\
    &\times\sum_{s=1}^{N}e^{i\phi_{rs}}\,\hat W(\tau_{rs})\,\hat\sigma^{(s)}_-\ket\Psi .
    \label{eq:C-atom}
\end{align}
In the frame rotating at $\omega_0$, $\hat H$ has no atomic term, so that $[\hat\sigma^{(r)}_-,\hat H_F]=0$. Since $[\hat\sigma^{(r)}_-,\hat\sigma^{(r)}_+]=1-2\hat n_r$ and $(\hat\sigma^{(r)}_-)^2=0$,
\begin{equation}
    [\hat\sigma^{(r)}_-,\hat H_{\rm int}]=\hbar\sqrt{\frac{\gamma v}{2}} \,(1-2\hat n_r)\sum_\eta\hat a_\eta(z_r) .
\end{equation}
Applying $\hat\sigma^{(r)}_-$ to $(\hat H-E)\ket\Psi=0$,
\begin{align}
    0={}&(\hat H-E)\,\hat\sigma^{(r)}_-\ket\Psi
    \notag\\
    &+\hbar\sqrt{\frac{\gamma v}{2}}\,(1-2\hat n_r) \sum_\eta\hat a_\eta(z_r)\ket\Psi,
\end{align}
and with Eq.~\eqref{eq:C-field} this is Eq.~\eqref{eq:C-atom}.


\paragraph*{Descent, nodes and dark condition.}
We now show Eqs.~\eqref{eq:BIC-props} of Theorem~2, that is, for $r=1,\dots,N$,
\begin{align}
    &\text{(a)}\quad \hat H\,\hat\sigma^{(r)}_-\ket\Psi=E\,\hat\sigma^{(r)}_-\ket\Psi,
    \label{eq:C-descent}
    \\
    &\text{(b)}\quad \hat{\mathbf E}^{(+)}(z_r)\ket\Psi=0,
    \label{eq:C-nodes}
    \\
    &\text{(c)}\quad \hat J\ket\Psi=0 ,
    \label{eq:C-dark}
\end{align}
which are Eqs.~\eqref{eq:descent}--\eqref{eq:dark-M}.

\emph{Step 1 (atoms to the right of $r$).} Applying $e^{i\phi_{r1}}\hat W(-\tau_{r1})$ to Eq.~\eqref{eq:C-noout} we obtain
\begin{align}
    0={}&\sum_{s<r}e^{i\phi_{rs}}\,\hat W(-\tau_{rs})\,\hat\sigma^{(s)}_-\ket\Psi+\hat\sigma^{(r)}_-\ket\Psi
    \notag
    \\
    &+\sum_{s>r}e^{i\phi_{rs}}\,\hat W(\tau_{rs})\,\hat\sigma^{(s)}_-\ket\Psi .
    \label{eq:C-noout-r}
\end{align}
Subtracting this vanishing expression from the sum in Eq.~\eqref{eq:C-atom}, the terms with $s\ge r$ cancel, and
\begin{align}
    &\sum_{s}e^{i\phi_{rs}}\hat W(\tau_{rs})\,\hat\sigma^{(s)}_-\ket\Psi
    \notag\\
    &\quad=\sum_{s<r}e^{i\phi_{rs}}\big[\hat W(\tau_{rs})-\hat W(-\tau_{rs})\big]\hat\sigma^{(s)}_-\ket\Psi
    \notag\\
    &\quad=-2i\sum_{s<r}e^{i\phi_{rs}}
    \sin\Big[\frac{(\hat H-E)\,\tau_{rs}}{\hbar}\Big]\hat\sigma^{(s)}_-\ket\Psi ,
    \label{eq:C-sum}
\end{align}
so that Eq.~\eqref{eq:C-atom} becomes the recursion~\eqref{eq:recursion}, whose right-hand side contains only the atoms to the left of $r$.

\emph{Step 2 (induction).} For $r=1$ the sum in Eq.~\eqref{eq:recursion} is empty, and $(\hat H-E)\hat\sigma^{(1)}_-\ket\Psi=0$. Assume $(\hat H-E)\hat\sigma^{(s)}_-\ket\Psi=0$ for all $s<r$. By the functional calculus, $f(\hat H-E)\,\hat\sigma^{(s)}_-\ket\Psi=f(0)\,\hat\sigma^{(s)}_-\ket\Psi$ for any function $f$, and in particular, for $s<r$,
\begin{equation}
    \sin\Big[\frac{(\hat H-E)\,\tau_{rs}}{\hbar}\Big]\hat\sigma^{(s)}_-\ket\Psi=\sin(0)\,\hat\sigma^{(s)}_-\ket\Psi=0 ,
\end{equation}
so that, by Eq.~\eqref{eq:recursion}, $(\hat H-E)\hat\sigma^{(r)}_-\ket\Psi=0$. Hence $(\hat H-E)\hat\sigma^{(r)}_-\ket\Psi=0$ for all $r$, which is (a).

\emph{Step 3 (nodes).} By (a), the left-hand side of Eq.~\eqref{eq:C-atom} vanishes and $\hat W(t)\,\hat\sigma^{(s)}_-\ket\Psi=\hat\sigma^{(s)}_-\ket\Psi$. Since $(1-2\hat n_r)^2=1$,
\begin{equation}
    \sum_{s=1}^{N}e^{i\phi_{rs}}\,\hat\sigma^{(s)}_-\ket\Psi=0 ,
    \label{eq:C-zero}
\end{equation}
and, by Eqs.~\eqref{eq:C-field} and~\eqref{eq:C-Efield}, $\hat{\mathbf E}^{(+)}(z_r)\ket\Psi=0$, which is (b).

\emph{Step 4 (dark condition).} Lastly, since $e^{i\phi_{rs}}=e^{i\phi_{r1}}e^{i\phi_{s1}}$ at the Bragg condition, Eq.~\eqref{eq:C-zero} is
\begin{equation}
    e^{i\phi_{r1}}\sum_{s=1}^{N}e^{i\phi_{s1}}\hat\sigma^{(s)}_-\ket\Psi =e^{i\phi_{r1}}\hat J\ket\Psi=0 ,
\end{equation}
which is (c).


\paragraph*{BIC with vanishing atomic part.}
We now show the first statement of Theorem~3, that a BIC with vanishing atomic part is the zero vector,
\begin{equation}
    a_K=0\quad\forall\,|K|=M\qquad\Longrightarrow\qquad\ket\Psi=0 ,
    \label{eq:C-inj}
\end{equation}
by induction on $M$. For $M=0$, $\mathcal H_0={\rm span}\{| G^{(N)},\{0\}\rangle \}$ and $\ket\Psi=a_\varnothing| G^{(N)},\{0\}\rangle =0$. Assume that Eq.~\eqref{eq:C-inj} holds in $\mathcal H_{M-1}$, and let all $a_K$ of $\ket\Psi$ vanish.

First, we show that $\hat\sigma^{(r)}_-\ket\Psi=0$ for every $r$. The atomic amplitudes of $\hat\sigma^{(r)}_-\ket\Psi$ are, for $|K'|=M-1$,
\begin{equation}
    \langle G^{(N)},\{0\}|\hat\sigma^{K'}_-\hat\sigma^{(r)}_-\ket\Psi=
    \begin{cases}
        a_{K'\cup\{r\}}, & r\notin K',\\
        0, & r\in K',
    \end{cases}
\end{equation}
since $\hat\sigma^{K'}_-\hat\sigma^{(r)}_-=\hat\sigma^{K'\cup\{r\}}_-$ for $r\notin K'$ and $(\hat\sigma^{(r)}_-)^2=0$. Because all $a_K$ vanish, the atomic part of $\hat\sigma^{(r)}_-\ket\Psi$ vanishes. This alone does not imply $\hat\sigma^{(r)}_-\ket\Psi=0$, because $\hat\sigma^{(r)}_-\ket\Psi$ may still have components with photons. Here, the induction hypothesis is used. By Eq.~\eqref{eq:C-descent}, $\hat\sigma^{(r)}_-\ket\Psi$ is either the zero vector or a BIC in $\mathcal H_{M-1}$, and its atomic part vanishes. By Eq.~\eqref{eq:C-inj} in $\mathcal H_{M-1}$, $\hat\sigma^{(r)}_-\ket\Psi=0$, including all its components with photons.

Next, we show that $\ket\Psi$ contains no excited atom. Writing
\begin{equation}
    \ket\Psi=\sum_{S}\hat\sigma^{S}_+\ket{G^{(N)}}\otimes\ket{f_S},
\end{equation}
where $S$ runs over the sets of excited atoms, including $S=\varnothing$, and $\ket{f_S}$ is the field state with $M-|S|$ photons,
\begin{equation}
    \hat\sigma^{(r)}_-\ket\Psi = \sum_{S\ni r}\hat\sigma^{S\setminus\{r\}}_+\ket{G^{(N)}}\otimes\ket{f_S}.
\end{equation}
The atomic configurations $S\setminus\{r\}$ are distinct for distinct $S$, so $\hat\sigma^{(r)}_-\ket\Psi=0$ implies $\ket{f_S}=0$ for every $S$ containing atom $r$. Since this holds for every $r$, $\ket{f_S}=0$ for all $S\neq\varnothing$, and $\ket\Psi=\ket{G^{(N)}}\otimes\ket{f_\varnothing}$ contains only photons.

Finally, by Eqs.~\eqref{eq:C-nodes} and~\eqref{eq:C-Efield} and $\hat\sigma^{(r)}_-\ket\Psi=0$,
\begin{align}
    \hat H_{\rm int}\ket\Psi={}&\hbar\sqrt{\frac{\gamma v}{2}}\sum_r
    \Big[\hat\sigma^{(r)}_+\sum_\eta\hat a_\eta(z_r)\ket\Psi
    \notag\\
    &+\sum_\eta\hat a^\dagger_\eta(z_r)\,\hat\sigma^{(r)}_-\ket\Psi\Big]=0 ,
\end{align}
so that $\ket\Psi$ is an $M$-photon eigenstate of the free field, $\hat H_F\ket\Psi=E\ket\Psi$. In the frequency basis of Eq.~\eqref{eq:H}, its amplitude $\psi$ satisfies
\begin{equation}
    \Big[\hbar\sum_{p=1}^{M}\Delta_{\alpha_p}-E\Big]\,
    \psi(\alpha_1\eta_1,\dots,\alpha_M\eta_M)=0 .
\end{equation}
At each point, either the bracket or $\psi$ must vanish. The bracket vanishes only on the hyperplane $\hbar\sum_p\Delta_{\alpha_p}=E$ of the $M$-dimensional frequency space, which has zero volume. Hence $\psi$ can be nonzero only on a set of measure zero, and the squared norm, an integral of $|\psi|^2$ over all frequencies, vanishes,
\begin{equation}
\langle\Psi|\Psi\rangle\propto\sum_{\eta_1\dots\eta_M}\int d\Delta_{\alpha_1}\cdots d\Delta_{\alpha_M}\,|\psi|^2=0 ,
\end{equation}
so that $\ket\Psi=0$. Physically, a free photon state with a sharp energy is a plane wave, which cannot be normalized.


\paragraph*{Zero eigenvalue.}
We now show the second statement of Theorem~3, that every BIC has zero eigenvalue, $E=0$. Since $\ket\Psi\neq0$, by Eq.~\eqref{eq:C-inj} not all atomic amplitudes vanish, so we can choose a configuration $K=\{k_1,\dots,k_M\}$ with $a_K\neq0$. We then remove the atomic excitations of $K$ one at a time. By Eq.~\eqref{eq:C-descent}, which holds in every sector, after each step the state is either the zero vector or a BIC with the same eigenvalue $E$ and one excitation less. After $M$ steps, $\hat\sigma^K_-\ket\Psi$ is therefore either the zero vector or an eigenstate in $\mathcal H_0$ with eigenvalue $E$. Since $\mathcal H_0$ contains only the ground state, $\hat\sigma^K_-\ket\Psi$ is proportional to $| G^{(N)},\{0\}\rangle $ and, by the definition of $a_K$,
\begin{equation}
    \hat\sigma^K_-\ket\Psi=a_K| G^{(N)},\{0\}\rangle \neq0 .
\end{equation}
Finally, in the frame rotating at $\omega_0$ the ground state has zero eigenvalue, $\hat H| G^{(N)},\{0\}\rangle =0$, since it contains neither photons nor excited atoms. Hence
\begin{equation}
    E\,a_K| G^{(N)},\{0\}\rangle =\hat H\,\hat\sigma^K_-\ket\Psi = a_K\,\hat H| G^{(N)},\{0\}\rangle =0 ,
\end{equation}
and, since $a_K\neq0$, $E=0$.


\paragraph*{Dimension bound.}
Since every BIC has zero eigenvalue, linear combinations of BICs are again BICs, and the dark subspace is the linear space
\begin{equation}
    \mathcal D_M=\big\{\ket\Psi\in\mathcal H_M:\ \hat H\ket\Psi=0,\      \langle\Psi|\Psi\rangle<\infty\big\}.
\end{equation}
The map $\mathcal P$ of Theorem~3, which assigns to each BIC its atomic part, is
\begin{equation}
    \mathcal P:\ \mathcal D_M\to\mathcal A_M,\qquad    \ket\Psi\mapsto\sum_{|K|=M}a_K\,\hat\sigma^K_+| G^{(N)},\{0\}\rangle  .
\end{equation}
The map $\mathcal P$ is linear, and a linear map is injective if and only if its kernel contains only the zero vector. Since every nonzero element of $\mathcal D_M$ is a BIC, by Eq.~\eqref{eq:C-inj}
\begin{equation}
    \mathcal P\ket\Psi=0 \Longrightarrow \ket\Psi=0, \qquad\text{i.e.,}\qquad \ker\mathcal P=\{0\},
\end{equation}
so that $\mathcal P$ is injective. In other words, two BICs with the same atomic part coincide, and the photonic components of a BIC are fixed by its atomic part. The image of $\mathcal P$ lies in $\ker\hat J\cap\mathcal A_M$. Indeed, by Eq.~\eqref{eq:C-dark}, for every $K'$ with $|K'|=M-1$,
\begin{equation}
    0=\langle G^{(N)},\{0\}|\hat\sigma^{K'}_-\hat J\ket\Psi   = \sum_{r\notin K'}e^{i\phi_{r1}}\,a_{K'\cup\{r\}} ,
\end{equation}
and the right-hand side is the component of $\hat J\,\mathcal P\ket\Psi$ along $\hat\sigma^{K'}_+| G^{(N)},\{0\}\rangle $, so that $\hat J\,\mathcal P\ket\Psi=0$. Since $\mathcal P$ is an injective linear map from $\mathcal D_M$ into $\ker\hat J\cap\mathcal A_M$,
\begin{equation}
    \dim\mathcal D_M=\dim\mathcal P(\mathcal D_M)  \le  \dim\big(\ker\hat J\cap\mathcal A_M\big),
\end{equation}
which equals $\binom NM-\binom N{M-1}$ for $M\le N/2$ and zero for $M>N/2$ (Sec.~\ref{sec:dimension}). This is Eq.~\eqref{eq:dim-bound}.

According to Theorem~4, the Rumer states of Sec.~\ref{sec:rumer} are as many linearly independent BICs as the right-hand side of Eq.~\eqref{eq:C-theorem}. Hence, the bound is saturated, and $\mathcal P$ is an isomorphism of $\mathcal D_M$ onto $\ker\hat J\cap\mathcal A_M$ for every $\gamma\tau$.


\section{Gram matrices of the dark subspace}
\label{app:gram}

\subsection{Single excitation: biclet basis}
\label{app:gram1}

The Gram matrix of the biclets~\eqref{eq:biclet} follows from Eq.~\eqref{eq:G}. Each biclet has squared norm $2+\gamma\tau$. The biclets $\ket{\beta_r}$ and $\ket{\beta_{r\pm1}}$ share one atom while their segments touch only at a point, so they are nonorthogonal. Any other two biclets share neither atoms nor segments and are orthogonal. Hence, for $r,s=1,\dots,N-1$,
\begin{equation}
    G^{(M=1)}_{rs}=\langle\beta_r|\beta_s\rangle = (2+\gamma\tau)\,\delta_{rs}-e^{i\phi}\,\delta_{|r-s|,1},
\label{eq:G1}
\end{equation}
which is Eq.~\eqref{eq:gram-adjacent}. In the rest of this subsection $G\equiv G^{(M=1)}$.

\paragraph*{Inverse.} For a tridiagonal matrix $T$ of size $N-1$ with diagonal elements $a$ and off-diagonal elements $b$, the inverse reads~\cite{Usmani1994}
\begin{equation}
    (T^{-1})_{rs}=(-b)^{|r-s|}\,
    \frac{\zeta_{\min(r,s)-1}\,\xi_{\max(r,s)+1}}{\zeta_{N-1}},
\end{equation}
where $\zeta_r$ and $\xi_r$ are the solutions of the forward and backward
recurrences
\begin{align}
    \zeta_r&=a\,\zeta_{r-1}-b^2\zeta_{r-2}, &\zeta_0&=1,\ \zeta_{-1}=0,\\
    \xi_r&=a\,\xi_{r+1}-b^2\xi_{r+2}, &\xi_{N}&=1,\ \xi_{N+1}=0 .
\end{align}
For the biclets, $a=2+\gamma\tau$ and $b=-e^{i\phi}$. With $\cosh\theta=1+\gamma\tau/2$, Eq.~\eqref{eq:theta_g}, and $b^2=1$, the solutions of the recurrences are
\begin{equation}
    \zeta_r=\frac{\sinh[(r+1)\theta]}{\sinh\theta},\qquad
    \xi_r=\frac{\sinh[(N-r+1)\theta]}{\sinh\theta},
\end{equation}
and, since $(-b)^{|r-s|}=e^{i\phi_{rs}}$,
\begin{small}
\begin{equation}
    \big(G^{-1}\big)_{rs} =\frac{e^{i\phi_{rs}} \sinh\big[\theta\min(r,s)\big] \sinh\big[\theta\big(N-\max(r,s)\big)\big]}{\sinh\theta\sinh(N\theta)},
\label{eq:Ginv}
\end{equation}
\end{small}
which is Eq.~\eqref{eq:Ginv-closed}. Since $\sinh(N\theta)>0$ for $\theta>0$ and, in the Markovian limit $\theta\to0$, $\big(G^{-1}\big)_{rs}\to e^{i\phi_{rs}}\min(r,s)[N-\max(r,s)]/N$ is finite, $G$ is invertible and the $N-1$ biclets are linearly independent for all $\gamma\tau$.
In the opposite limit, $\gamma\tau\to\infty$, the overlap between two biclets that share an atom becomes negligible compared with their squared norm, and $(2+\gamma\tau)\,G^{-1}\to \hat{1}$.

\subsection{Multiple excitations: Rumer basis}
\label{app:permanent}
\label{app:gramM}

Let $\ket{\Pi_\kappa}$ and $\ket{\Pi_\lambda}$ be two products of BCOs on $M$ pairwise disjoint pairs, Eq.~\eqref{eq:rumer-state}, with pairs $\kappa_s=(i_s,j_s)$ and $\lambda_t=(k_t,l_t)$, $s,t=1,\dots,M$. The Rumer states are a particular case. Since the pairs of each product are disjoint,
\begin{equation}
    u^{(\kappa_s)}_r\,u^{(\kappa_{s'})}_r=0\qquad(s\neq s'),
\label{eq:disjoint}
\end{equation}
and the order of the BCOs is irrelevant since they commute. For $M=2$, from Eq.~\eqref{eq:commutator} and since $\hat B_{\kappa_s}$ and $\hat\Lambda_{\kappa_s,\lambda_t}$
annihilate the ground state,
\begin{align}
    \braket{\Pi_\kappa}{\Pi_\lambda}={}&G_{\kappa_1,\lambda_1}G_{\kappa_2,\lambda_2} + G_{\kappa_1,\lambda_2}G_{\kappa_2,\lambda_1}
    \notag\\
    &-2\sum_r\big(u^{(\kappa_1)}_ru^{(\kappa_2)}_r\big)^*u^{(\lambda_1)}_ru^{(\lambda_2)}_r ,
\end{align}
with $G_{\kappa_s,\lambda_t}\equiv G_{i_sj_s,k_tl_t}$ given by Eq.~\eqref{eq:G}. The last term, which stems from $\hat\Lambda$, vanishes by Eq.~\eqref{eq:disjoint}.
For general $M$, by Eq.~\eqref{eq:commutator}, for each $\hat{B}_{\kappa_s}$ moved to the right there is either a contraction with some $\hat B^\dagger_{\lambda_t}$, with the factor $G_{\kappa_s,\lambda_t}$, or a term with $\hat\Lambda_{\kappa_s,\lambda_t}$. The latter always contains the coefficients of two different pairs of the same state on a common atom, and vanishes. Within these overlaps the BCOs therefore satisfy the commutation relations of bosonic modes with commutator $G_{\kappa_s,\lambda_t}$, and by Wick's theorem
\begin{equation}
    \begin{aligned}
    G^{(M)}_{\kappa\lambda} = \braket{\Pi_\kappa}{\Pi_\lambda} &=\sum_{\pi\in S_M}\prod_{s=1}^{M}G_{\kappa_s,\lambda_{\pi(s)}}\\
    &=\operatorname{perm}\big[G_{\kappa_s,\lambda_t}\big],
    \end{aligned}
    \label{eq:GM}
\end{equation}
which is Eq.~\eqref{eq:gram-M}. If the pairs of $\kappa$ share neither atoms nor segments, $G_{\kappa_s,\kappa_{s'}}=0$ for $s\neq s'$, only the identity permutation contributes to $G^{(M)}_{\kappa\kappa}$, and Eq.~\eqref{eq:GM} becomes Eq.~\eqref{eq:gram-factor}. Unlike the single-excitation case, we are not aware of a closed form for the inverse of Eq.~\eqref{eq:GM}, which we compute numerically.

As an example, for $N=4$ and $M=2$ the Rumer basis is
$\ket{\Pi_1}=\hat B^\dagger_{21}\hat B^\dagger_{43}\ket{G^{(4)},\{0\}}$ and
$\ket{\Pi_2}=\hat B^\dagger_{41}\hat B^\dagger_{32}\ket{G^{(4)},\{0\}}$.
From Eq.~\eqref{eq:G}, $G_{21,21}=G_{43,43}=G_{32,32}=2+\gamma\tau$,
$G_{41,41}=2+3\gamma\tau$, $G_{21,41}=G_{43,41}=1+\gamma\tau$,
$G_{21,32}=G_{43,32}=-e^{i\phi}$, $G_{41,32}=e^{i\phi}\gamma\tau$ and
$G_{21,43}=0$, so that
\begin{equation}
    G^{(2)}=
    \begin{pmatrix}
    (2+\gamma\tau)^2 & -2e^{i\phi}(1+\gamma\tau)\\
    -2e^{i\phi}(1+\gamma\tau) & 4(1+\gamma\tau)^2
    \end{pmatrix}.
    \label{eq:GM-example}
\end{equation}


\section{Field intensity of a dark state}
\label{app:intensity}

We compute the field intensity
\begin{equation}
    I(x)=\frac{\epsilon_0c}{2}\bra\Psi\hat{\mathbf E}^{(-)}(x)\,\hat{\mathbf E}^{(+)}(x)\ket\Psi =\frac{\epsilon_0c}{2}\,\big\lVert\hat{\mathbf E}^{(+)}(x)\ket\Psi\big\rVert^2
    \label{eq:I-def}
\end{equation}
of a dark state $\ket\Psi=\sum_\lambda c_\lambda\ket{\Pi_\lambda}$.

\paragraph*{Field operator.}
Inserting the transformation of Sec.~\ref{sec:bco} into Eq.~\eqref{eq:Efield}, the integral over $\Delta_\alpha$ is $2\pi v\,\delta(x-x')$, and
\begin{equation}
    \hat{\mathbf E}^{(+)}(x)=\sqrt{2\pi v}\mathcal E_0\hat{\mathbf e}_0
    \sum_{\eta=\pm1}\hat a_\eta(x),
    \label{eq:E-real}
\end{equation}
which commutes with the atomic operators.

\paragraph*{Action on a BIC.}
Since the photonic part of the BCO~\eqref{eq:BCO} is linear in $\hat a^\dagger_\eta(x')$, the commutator of $\hat{\mathbf E}^{(+)}(x)$ with a BCO is a number,
\begin{equation}
    \begin{aligned}
    \big[\hat{\mathbf E}^{(+)}(x),\hat B^\dagger_{ij}\big]
    &=i\sqrt{\pi\gamma}\,\mathcal E_0\hat{\mathbf e}_0
    \sum_{\eta}\eta\,e^{i\eta k_0(x-z_i)}\,\mathbf 1_{[z_j,z_i]}(x)\\
    &=-2\sqrt{\pi\gamma}\,\mathcal E_0\hat{\mathbf e}_0\,
    \sin\big[k_0(x-z_i)\big]\,\mathbf 1_{[z_j,z_i]}(x)\\
    &\equiv\mathcal E_{ij}(x),
    \end{aligned}
\label{eq:Aij}
\end{equation}
the field amplitude of the BIC $\hat B^\dagger_{ij}| G^{(N)},\{0\}\rangle $, which vanishes outside $[z_j,z_i]$ and at every atom inside it.

\paragraph*{Action on a dark state.}
Moving $\hat{\mathbf E}^{(+)}(x)$ to the right through the BCOs of a Rumer state, each commutator is a number and $\hat{\mathbf E}^{(+)}(x)| G^{(N)},\{0\}\rangle =0$, so
\begin{equation}
    \hat{\mathbf E}^{(+)}(x)\ket{\Pi_\lambda} =\sum_{t=1}^{M}\mathcal E_{\lambda_t}(x)\,\ket{\Pi_\lambda^{(\hat t)}},
    \label{eq:E-on-Pi}
\end{equation}
with $\ket{\Pi_\lambda^{(\hat t)}}\equiv\prod_{t'\neq t}\hat B^\dagger_{\lambda_{t'}}| G^{(N)},\{0\}\rangle $. In each term the photon of one BIC is removed and the other $M-1$ BCOs remain. In Eq.~\eqref{eq:I-def}, the overlap $\braket{\Pi_\kappa^{(\hat s)}}{\Pi_\lambda^{(\hat t)}}$ of the remaining products follows from the same argument as Eq.~\eqref{eq:gram-M}. It is the permanent of $[G_{\kappa_{s'},\lambda_{t'}}]$ with row $s$ and column $t$ deleted, equal to $1$ for $M=1$. Therefore
\begin{equation}
    \begin{aligned}
    I(x)={}&\frac{\epsilon_0c}{2}\sum_{\kappa,\lambda}c^*_\kappa c_\lambda
    \sum_{s,t=1}^{M}\mathcal E^*_{\kappa_s}(x)\,\mathcal E_{\lambda_t}(x)\\
    &\times\operatorname{perm}\big[G_{\kappa_{s'},\lambda_{t'}}\big]_{s'\neq s,\,t'\neq t}.
    \end{aligned}
    \label{eq:I-general}
\end{equation}
For a single normalized BIC, $M=1$ and $c=1/\sqrt{2+\gamma\tau_{ij}}$, Eq.~\eqref{eq:I-general} is Eq.~\eqref{eq:intensity}.


\section{Preparation of target dark states}
\label{app:preparation}

\paragraph*{Bound on the trapping probability.}
We define the inner product $(u,w)=u^\dagger G_0^{-1}w$, where the Gram matrix $G_0$ is Hermitian and positive-definite.
For $u=G_0\,d$ and $w=G\,d$, with $d^\dagger G\,d=1$,
\begin{equation}
    (u,w)=1,\quad (u,u)=d^\dagger G_0 d,\quad (w,w)=d^\dagger GG_0^{-1}Gd .
\end{equation}
By the Cauchy--Schwarz inequality, $|(u,w)|^2\le(u,u)\,(w,w)$, so that $1/(d^\dagger G\,G_0^{-1}G\,d)\le d^\dagger G_0\,d$. With Eq.~\eqref{eq:Fprep}, this is Eq.~\eqref{eq:Fbound}.

\paragraph*{Single excitation.}
Throughout this appendix $\phi=2n\pi$, so that $e^{i\phi}=1$. For $M=1$ the Rumer states are the biclets, $\ket{\Pi_m}=\ket{\beta_m}$. By Eq.~\eqref{eq:gram-adjacent},
\begin{equation}
    G=G_0+\gamma\tau\,\hat{1},\qquad
    (G_0)_{mm'}=2\,\delta_{mm'}-\delta_{|m-m'|,1}.
    \label{eq:G-M1}
\end{equation}
Since $G_0$ is $G$ at $\gamma\tau=0$, from Eq.~\eqref{eq:Ginv-closed} in the limit $\theta\to0$,
\begin{equation}
    \big(G_0^{-1}\big)_{mm'}=\frac{\min(m,m')\,[N-\max(m,m')]}{N}.
    \label{eq:G0inv}
\end{equation}
The targets below are simplest to write with coefficients $d$ that do not satisfy $d^\dagger G\,d=1$, such as $d=(1,\dots,1)$. The normalized coefficients are $d/\sqrt{d^\dagger G\,d}$. 
By Eq.~\eqref{eq:prep} with $\ket{\psi_\perp}=0$, the atomic coefficients are $a=\alpha\,G_0^{-1}G\,d/\sqrt{d^\dagger G\,d}$, that is, $a\propto d+\gamma\tau\,G_0^{-1}d$, and
\begin{align}
    \ket{\psi_0} =& \sum_{m=1}^{N-1}a_m\big(\hat\sigma^{(m+1)}_+-\hat\sigma^{(m)}_+\big)
    | G^{(N)},\{0\}\rangle  \notag
    \\
    =& \sum_{r=1}^{N}\big(a_{r-1}-a_r\big)\,\hat\sigma^{(r)}_+| G^{(N)},\{0\}\rangle ,
    \label{eq:psi0-M1}
\end{align}
with $a_0=a_N=0$. From Eq.~\eqref{eq:Fprep} written
in terms of the normalized coefficients and Eq.~\eqref{eq:G-M1},
\begin{equation}
    F=\frac{d^\dagger G\,d}{d^\dagger G\,G_0^{-1}G\,d}
    =\frac{d^\dagger G_0\,d+\gamma\tau\,d^\dagger d}
    {d^\dagger G_0\,d+2\gamma\tau\,d^\dagger d+(\gamma\tau)^2\,d^\dagger G_0^{-1}d}.
    \label{eq:F-M1}
\end{equation}
Similarly, the weight of the atomic part of the target, the right-hand side of
Eq.~\eqref{eq:Fbound}, is $d^\dagger G_0\,d/d^\dagger G\,d$, and its photonic
weight is
\begin{equation}
    P_{\rm ph}=1-\frac{d^\dagger G_0\,d}{d^\dagger G\,d}=\frac{\gamma\tau\,d^\dagger d}{d^\dagger G_0\,d+\gamma\tau\,d^\dagger d}.
    \label{eq:pph-M1} 
\end{equation}
For each target, $\ket{\psi_0}$ and $F$ thus follow from $G_0^{-1}d$ and the three scalars $d^\dagger G_0\,d$, $d^\dagger d$ and $d^\dagger G_0^{-1}d$.

\paragraph*{Target (a).}
By Eq.~\eqref{eq:biclet-decomposition}, the BIC of the end atoms is the sum of all the biclets, so that $d_m=1$ for every $m$. Each interior row of $G_0$ adds up to zero, so 
\begin{align*}
    d^\dagger G_0\,d=&2,\\
    d^\dagger d=&N-1, \\
    (G_0\,d)_m=&\delta_{m,1}+\delta_{m,N-1}.
\end{align*}
From Eq.~\eqref{eq:G0inv},
\begin{equation}
    y_m\equiv\big(G_0^{-1}d\big)_m=\frac{m(N-m)}{2},
    \label{eq:Ginv-bell}
\end{equation}
and 
\begin{equation}
    d^\dagger G_0^{-1}d=\sum_{m=1}^{N-1}y_m=N\frac{N^2-1}{12}.
\end{equation}
The atomic coefficients and the amplitudes on the atoms are therefore
\begin{align}
    a_m &= \alpha \frac{1+\gamma\tau y_m}{\sqrt{2+\gamma\tau(N-1)}},\\
    a_{r-1}-a_r &= \alpha\,\frac{\delta_{r,N}-\delta_{r,1}+(\gamma\tau/2)(2r-N-1)}
    {\sqrt{2+\gamma\tau(N-1)}},
\end{align}
respectively, with $m=1,\dots,N-1$ and $r=1,\dots,N$. Inserting these amplitudes in Eq.~\eqref{eq:psi0-M1} we obtain Eq.~\eqref{eq:prep-bell}, and from Eq.~\eqref{eq:F-M1}
\begin{equation}
    F = \frac{2+(N-1)\gamma\tau} {2+2(N-1)\gamma\tau+(N^2-1)N(\gamma\tau)^2/12}.
    \label{eq:F-bell}
\end{equation}
For $N\gg1$ and $N\gamma\tau\gg1$, the numerator is dominated by $N\gamma\tau$ and the denominator by $N^3(\gamma\tau)^2/12$, so that $F\approx12/(N^2\gamma\tau)$.

\paragraph*{Target (b).}
Here $d_m=\delta_{m,1}+\delta_{m,N-1}$. For $N\ge4$, the biclets $1$ and $N-1$
do not share an atom, so $d^\dagger G_0\,d=4$ and $d^\dagger d=2$.
From Eq.~\eqref{eq:G0inv},
\begin{equation}
    (G_0^{-1}d)_m=\frac{N-m}{N}+\frac{m}{N}=1    
\end{equation}
for every $m$, and $d^\dagger G_0^{-1}d=2$. With these results, the initial state and the trapping probability quoted in Sec.~\ref{sec:ex-preparation} follow from Eqs.~\eqref{eq:psi0-M1} and~\eqref{eq:F-M1}.

\paragraph*{Target (d).}
Dividing the numerator and the denominator of Eq.~\eqref{eq:pph-M1} by
$d^\dagger d$,
\begin{equation}
    P_{\rm ph}=\frac{\gamma\tau}{R+\gamma\tau},\qquad
    R=\frac{d^\dagger G_0\,d}{d^\dagger d}.
    \label{eq:pph-R}
\end{equation}
The photonic weight is therefore largest when the Rayleigh quotient $R$ is
smallest, that is, when $d$ is the eigenvector of $G_0$ with the smallest
eigenvalue. The eigenvalues and eigenvectors of the tridiagonal matrix $G_0$
are~\cite{Noschese2013}
\begin{equation}
    \epsilon^{(0)}_k=2-2\cos\frac{k\pi}{N},\quad
    d^{(k)}_m=\sin\frac{k\pi m}{N},\quad k=1,\dots,N-1,
    \label{eq:G0-eig}
\end{equation}
so the target has $d_m=\sin(\pi m/N)$ and $P_{\rm ph}=\gamma\tau/(\epsilon+\gamma\tau)$, with $\epsilon=\epsilon^{(0)}_1=2-2\cos(\pi/N)$. 
Since $G_0\,d=\epsilon\,d$, and hence $G\,d=(\epsilon+\gamma\tau)\,d$, the atomic coefficients are
\begin{equation*}
    a=\alpha\frac{\epsilon+\gamma\tau}{\epsilon} \frac{d}{\sqrt{d^\dagger Gd}}, 
\end{equation*}
so the initial state is the atomic part of the target itself.
Its amplitudes on the atoms are proportional to $d_{r-1}-d_r=-2\sin[\pi/(2N)]\cos[\pi(r-\tfrac12)/N]$, so that, up to a
global sign,
\begin{equation}
    \ket{\psi_0}=\sqrt{\frac{2}{N}}\sum_{r=1}^{N}
    \cos\frac{\pi(r-\frac12)}{N}\,\hat\sigma^{(r)}_+| G^{(N)},\{0\}\rangle ,
    \label{eq:psi0-d}
\end{equation}
which does not depend on $\gamma\tau$. With $d^\dagger G_0\,d=\epsilon\,d^\dagger d$ and $d^\dagger G_0^{-1}d=d^\dagger d/\epsilon$, from Eq.~\eqref{eq:F-M1}, $F=\epsilon/(\epsilon+\gamma\tau)=1-P_{\rm ph}$, the weight of the atomic part of the target, so that the bound~\eqref{eq:Fbound} is saturated. 
For $N\gg1$, $\epsilon\approx\pi^2/N^2$, and $F\approx\pi^2/(N^2\gamma\tau)$ when $N^2\gamma\tau\gg\pi^2$.

\section{First-order correction to the trapping probability}
\label{app:first-order}

We derive Eq.~\eqref{eq:first-order}. Let the initial state be the normalized atomic part of a Rumer state, $\ket{\psi_0}=2^{-M/2}\ket{\Pi^{\rm at}_\kappa}$. Since its field is in vacuum, $v_\lambda=\braket{\Pi_\lambda}{\psi_0}=2^{-M/2}(G_0)_{\lambda\kappa}$. Every photon of a Rumer state carries a factor $\sqrt{\gamma\tau}$, so, as in Sec.~\ref{sec:sc-field}, $G=G_0+\gamma\tau\,G_1+O((\gamma\tau)^2)$, where $G_1$ is the Gram matrix of the one-photon components. Then $G^{-1}=G_0^{-1}-\gamma\tau\,G_0^{-1}G_1G_0^{-1}$ to first order, and from Eq.~\eqref{eq:trapped-fraction}
\begin{equation}
    F=2^{-M}\big[(G_0)_{\kappa\kappa}-\gamma\tau\,(G_1)_{\kappa\kappa}\big]
    =1-\frac{\gamma\tau}{2^{M}}\,(G_1)_{\kappa\kappa},
    \label{eq:F-first}
\end{equation}
with $(G_0)_{\kappa\kappa}=2^{M}$. In the one-photon component of $\ket{\Pi_\kappa}$ the photon belongs to one of the $M$ pairs. If it belongs to the pair $(i,j)$, it occupies $i-j$ segments and the remaining pairs contribute $2^{M-1}$ to the squared norm. The $M$ terms are mutually orthogonal because they differ in their atomic configuration, so
\begin{equation}
    (G_1)_{\kappa\kappa}=2^{M-1}\sum_{(i,j)\in\kappa}(i-j).
    \label{eq:G1-first}
\end{equation}
Using $\tau_{ij}=(i-j)\tau$ and the mean pair delay $\bar\tau=M^{-1}\sum_{(i,j)\in\kappa}\tau_{ij}$,
\begin{equation}
    1-F\simeq\frac{\gamma}{2}\sum_{(i,j)\in\kappa}\tau_{ij}=\frac{M\gamma\bar\tau}{2},
    \label{eq:first-order-app}
\end{equation}
which is Eq.~\eqref{eq:first-order} for $M=N/2$. Each pair contributes its photon probability~\eqref{eq:Pph} to lowest order. Neither the half filling nor the Rumer rule is used, so Eq.~\eqref{eq:first-order-app} holds for any set of $M\le N/2$ disjoint pairs. The perturbative expansion of $G^{-1}$ requires $\gamma\tau\lVert G_0^{-1}G_1\rVert\ll1$. Because the smallest eigenvalue of $G_0$ over a pair of length $L=i-j$ scales as $L^{-2}$ [cf. Eq.~\eqref{eq:G0-eig}], this yields the condition $(i-j)^2\gamma\tau\ll1$ of Sec.~\ref{sec:scaling}, consistent with the closed form $F_1$ of Appendix~\ref{app:IV-V}, for which $1-F_1=(L\gamma\tau/2)[1+O(L^2\gamma\tau)]$.

\section{Trapping probability for the all-biclet state and nested pairs}
\label{app:IV-V}

\textit{All-biclet state.} Since $\ket{\Pi_{\rm IV}}\in\mathcal D_M$, the projector satisfies $\hat P_{\mathcal D_M}\ge\ket{\Pi_{\rm IV}}\bra{\Pi_{\rm IV}}/\braket{\Pi_{\rm IV}}{\Pi_{\rm IV}}$, and therefore $F_{\rm IV}\ge|\braket{\Pi_{\rm IV}}{\psi_0}|^2/\braket{\Pi_{\rm IV}}{\Pi_{\rm IV}}$. The pairs $(2p+2,2p+1)$ share neither atoms nor segments, so by Eq.~\eqref{eq:gram-factor} the squared norm is the product of the squared norms of the pairs, $\braket{\Pi_{\rm IV}}{\Pi_{\rm IV}}=(2+\gamma\tau)^{M}$, where $2$ comes from the atoms and $\gamma\tau$ from the photon in the segment. The atomic part of $\ket{\Pi_{\rm IV}}$ is $2^{M/2}\ket{\psi_0}$ and the field of $\ket{\psi_0}$ is in vacuum, so $\braket{\Pi_{\rm IV}}{\psi_0}=2^{M/2}$. Then
\begin{equation}
    F_{\rm IV}\ge\frac{2^{M}}{(2+\gamma\tau)^{M}}=\Big(1+\frac{\gamma\tau}{2}\Big)^{-N/2},
\end{equation}
which is Eq.~\eqref{eq:bound-IV}, with $\tanh[\tfrac12\ln(1+4/\gamma\tau)]=1/(1+\gamma\tau/2)$. The equality holds for $N=2$ and for $\gamma\tau=0$. Otherwise, the other Rumer states contribute at order $(\gamma\tau)^4$, with a coefficient that grows with $N$.

\textit{Nested pairs.} Consider first a single excitation in the pair formed by the end atoms of a chain of $2m$ atoms, $\ket{\psi_0}=\hat S^{\dagger}_{2m,1}\ket{G^{(2m)},\{0\}}$. Only the first and last biclets overlap with it, so $v_1=v_{2m-1}=1/\sqrt2$ and the other components of $v$ vanish, and from Eqs.~\eqref{eq:trapped-fraction} and~\eqref{eq:Ginv-closed} with $N\to2m$,
\begin{equation}
    F_1(m)=\frac{\sinh[(2m-1)\theta]+\sinh\theta}{\sinh(2m\theta)}
    =\frac{\cosh[(m-1)\theta]}{\cosh(m\theta)}.
\end{equation}
The state (V) consists of $N/2$ such pairs, the pair $k$ enclosing $2m=N+2-2k$ atoms. Treating the layers as independent, that is, computing each pair as if the atoms it encloses were in the ground state, the product telescopes,
\begin{equation}
    F_{\rm V}\simeq\prod_{m=1}^{N/2}\frac{\cosh[(m-1)\theta]}{\cosh(m\theta)}=\frac{1}{\cosh(N\theta/2)}=\frac{2\,e^{-N\theta/2}}{1+e^{-N\theta}},
\end{equation}
which is Eq.~\eqref{eq:fit-V}. The approximation is exact for $N=2$ and to first order in $\gamma\tau$ for every $N$.

\begin{figure}
    \centering
    \includegraphics[width=0.9\linewidth]{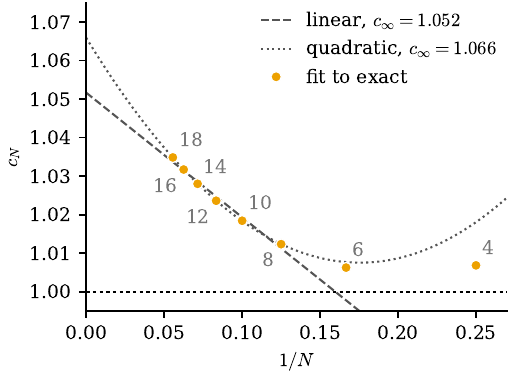}
    \caption{Fitted factor $c_N$ of the nested-pair trapping probability, Eq.~\eqref{eq:fit-V} with $N\to c_NN$, as a function of $1/N$, from the exact projection for $N=4,\dots,18$ (circles). Lines show the linear (dashed) and quadratic (dotted) extrapolations in $1/N$ over $N=8,\dots,18$, with $c_\infty=1.052$ and $1.066$, respectively.}
    \label{fig:cN}
\end{figure}

The overlap between the photons of different layers is neglected, and it is accounted for by a factor $c_N$ that rescales the number of layers, $N\to c_NN$, in Eq.~\eqref{eq:fit-V}. We fit $c_N$ to the exact projection for each $N=4,\dots,18$ by least squares on the absolute deviation of $F_{\rm V}$, over the delays $\gamma\tau\ge10^{-4}$ at which the exact $F_{\rm V}$ falls from $0.999$ to $10^{-3}$ (Fig.~\ref{fig:cN}). It lies between $1.006$ and $1.035$ and grows monotonically for $N\ge6$, and its extrapolation to $N\to\infty$ is $c_\infty=1.066$ with a quadratic fit in $1/N$ and $1.052$ with a linear one, both over $N=8,\dots,18$. We use $c_\infty=1.066$ for the long chains of Figs.~\ref{fig:long-chains} and~\ref{fig:crossover}. With this rescaling, the inflection point of $F_{\rm V}$ on the logarithmic axis lies at $N\gamma\bar\tau^*\simeq4.28/c_N^2$ for $\gamma\tau\ll1$, that is, at $3.77$ with $c_\infty=1.066$ and at $3.87$ with $1.052$, compared with $3.74$--$3.75$ from the exact projection for $8\le N\le18$. At finite $N$, the inflection of Eq.~\eqref{eq:fit-V} with the fitted $c_N$ lies $10\%$ above the exact value for $N=10$ and $6\%$ above for $N=18$, since $c_N$ is fitted to the whole decay of $F_{\rm V}$ and not to its slope at the crossover. Hence, the law $N\gamma\bar\tau^*\simeq3.7$ follows from the exact projection for $8\le N\le18$, and its extension to larger $N$ relies on Eq.~\eqref{eq:fit-V} with $c_\infty$. The rescaling also multiplies the first-order loss by $c_N^2$, so that for $N\gamma\bar\tau\ll1$ we use Eq.~\eqref{eq:first-order} instead.

\end{document}